\documentclass[11pt,a4paper]{article}
\usepackage[T1]{fontenc}
\usepackage{lmodern}
\usepackage{amsmath,amssymb,amsthm,mathtools}
\usepackage{microtype,booktabs,array,enumitem,tikz,caption}
\usepackage[margin=25mm,top=22mm,bottom=23mm]{geometry}
\usepackage[unicode,colorlinks,bookmarksopen=false]{hyperref}
\definecolor{ink}{HTML}{182D40}
\definecolor{accent}{HTML}{006862}
\definecolor{graytext}{HTML}{445462}
\definecolor{rust}{HTML}{9C481E}
\hypersetup{linkcolor=black,citecolor=blue!45!black,urlcolor=blue!55!black,
 pdftitle={Online Weighted Stochastic Matching: Nearly Tight Bounds and Separations},
 pdfauthor={Michal Feldman, Mathieu Molina}}
\newcommand{\E}{\mathbb E}
\newcommand{\Prob}{\mathbb P}
\newcommand{\R}{\mathbb R}
\newcommand{\ind}{\mathbf 1}
\newcommand{\dd}{\,d}
\newtheorem{theorem}{Theorem}[section]
\newtheorem{corollary}[theorem]{Corollary}
\newtheorem{proposition}{Proposition}[section]
\newtheorem{lemma}[proposition]{Lemma}
\setlist{itemsep=2pt,topsep=4pt,leftmargin=1.5em}
\allowdisplaybreaks[1]
\title{Online Weighted Stochastic Matching:\\
       Nearly Tight Bounds and Separations}
\author{Michal Feldman\\{\normalsize Tel Aviv University}
        \and
        Mathieu Molina\\{\normalsize Tel Aviv University}}
\date{}

\begin{document}
\setlength{\abovedisplayskip}{9pt plus 2pt minus 4pt}
\setlength{\belowdisplayskip}{9pt plus 2pt minus 4pt}
\maketitle
\vspace{-1em}

\begin{abstract}
D\"utting, Feldman and Molina determined the optimal competitive ratio for unweighted online bipartite matching with known Poisson arrival rates. Their bound is tight even for exchangeable instances, where permuting the offline vertices leaves the arrival law unchanged.

For exchangeable instances with \(m\) offline vertices, we prove that the optimal ratio is \(\gamma+\Theta(1/\sqrt m)\) both for weights on arriving vertices and for arbitrary edge weights. The worst-case ratio \(\gamma\simeq0.70131\) is approached only as \(m\to\infty\).

For general instances with arbitrary edge weights, we give a simple algorithm with competitive ratio approximately \(0.70042\). Surprisingly, even with weights only on arriving vertices, no online algorithm can guarantee \(\gamma\) on general instances. This strict separation contrasts with the unweighted case, even though all four weighted ratios lie within \(10^{-3}\) of one another.
\end{abstract}

\section{Introduction}\label{sec:intro}

In online bipartite matching, one side of the graph is known in advance. We call these vertices \emph{jobs}. Vertices on the other side, which we call \emph{buyers}, arrive one at a time. Each buyer reveals a list of eligible jobs and a payment for each. The algorithm must immediately assign the buyer to a free job on the list or reject the buyer. Each job can be used once. The goal is to maximize the total payment.

We consider independent homogeneous Poisson arrivals over a unit time interval. The rate of each buyer type is known in advance. An algorithm is \(c\)-competitive if its expected reward is at least \(c\) times the expected maximum weight of a matching chosen with full knowledge of the arrivals. The optimal competitive ratio is the largest \(c\) one can guarantee on every instance.

For unweighted matching, D\"utting, Feldman and Molina~\cite{DFM} proved that this ratio is \(1-e^{1-e}\simeq 0.8206\). The matching upper bound of Chierichetti, Giacchini, Panconesi and Vattani~\cite{CGPV} has a striking feature. Each buyer draws a list length and then chooses its neighbors uniformly at random. All free jobs look alike to the algorithm. It can take any free neighbor whenever one exists. Even so, these instances are as hard as the general unweighted problem.

With weights, the algorithm has a reason to reject a buyer even when a job is free. A more valuable buyer may need the job later. If some jobs are more likely than others to receive such offers, the algorithm must also decide \emph{which} job to save. Does this second decision make the worst case any harder?

We distinguish two choices of weights. With \emph{buyer weights}, all eligible edges of an arriving vertex have the same weight. With \emph{edge weights}, the payment can depend on the job. We write \(C_{\rm B}\) and \(C^*\) for the corresponding optimal ratios over all finite instances.

An instance is \emph{exchangeable} if permuting the jobs leaves the arrival law unchanged, including the payments.

\subsection{Our contributions}\label{sec:contributions}

\begin{theorem}[General edge weights]\label{thm:alpha}
For arbitrary edge weights and arbitrary neighborhoods, there is an \(\alpha\)-competitive algorithm, where \(\alpha\simeq0.70042\) is the unique root specified in Section~\ref{sec:algorithm}.
\end{theorem}

One integral equation determines \(\alpha\) and the probability that a job is available at each time. The algorithm uses this same probability for every job, regardless of the graph or the payments. 

\begin{theorem}[Exchangeable buyer weights]\label{thm:gamma}
For exchangeable instances with buyer weights, the optimal competitive ratio is \(\gamma\simeq0.70131\), characterized in Section~\ref{sec:sharp}.
\end{theorem}

The upper bound uses lists of lengths \(1,2,3,4,73\), a small fraction of buyers who can take any job, and rare high-paying buyers with a single choice. We prove a matching lower bound for all choices of list lengths, rates and payments.

\begin{theorem}[Exchangeable edge weights]\label{thm:exchange}
For exchangeable instances with arbitrary edge weights, the optimal competitive ratio is also \(\gamma\).
\end{theorem}

We prove this by replacing a list with unequal payments by a random initial segment of the list, sorted by payment. Every retained position pays the highest amount. An additional buyer type compensates for the assignments lost by shortening the lists.

For either choice of weights, we also determine the order of the finite-size correction. With \(m\) jobs the worst exchangeable ratio exceeds \(\gamma\) by between \(10^{-6}/\sqrt m\) and \(1/\sqrt m\). The key observation is that two different cuts bound the same offline allocation. Choosing the cheaper cut after seeing the capacities saves more than we lose to fluctuations in the number of free jobs online.

\begin{theorem}[Two populations]\label{thm:two}
There is a finite buyer-weighted instance with two populations of jobs on which every online algorithm has competitive ratio strictly below \(\gamma\).
\end{theorem}

Only one type of buyer can use both populations. Such a buyer can take one uniformly random job in the larger population or any job in the smaller one. Near the end, following the optimal policy for each population separately would send too many of these buyers to the smaller population. Section~\ref{sec:two} shows why saving more jobs cannot close the gap.

\begin{table}[!ht]
\centering
\caption{Optimal ratios over all finite market sizes for known Poisson arrivals, with \(\alpha\simeq0.70042\) and \(\gamma\simeq0.70131\).}
\label{tab:ratios}
\medskip
\renewcommand{\arraystretch}{1.13}
\begin{tabular*}{.91\linewidth}{@{\extracolsep{\fill}}lcc@{}}
\toprule
Weights & Exchangeable instances & General instances\\
\midrule
None~\cite{CGPV,DFM} & \(1-e^{1-e}\) & \(1-e^{1-e}\)\\
Arriving vertices & \(\gamma\) & \(\alpha\le C_{\rm B}<\gamma\)\\
Edges & \(\gamma\) & \(\alpha\le C^*<\gamma\)\\
\bottomrule
\end{tabular*}
\end{table}

Together, the results in Table~\ref{tab:ratios} give
\begin{equation}\label{eq:summary}
   \alpha\le C^*\le C_{\rm B}<\gamma .
\end{equation}
The inequality \(C^*\le C_{\rm B}\) follows by inclusion. Whether it is strict remains open.

\begin{corollary}[A fixed number of i.i.d.\ arrivals]\label{cor:iid}
The algorithm knows the number \(n\) of buyers and their common type distribution. The number \(m\) of jobs is unrestricted. As \(n\to\infty\), the optimal competitive ratios converge to the corresponding Poisson ratios in Table~\ref{tab:ratios}. Thus both exchangeable weighted models have limit \(\gamma\), and dropping exchangeability strictly lowers both limits.
\end{corollary}

\paragraph{AI disclosure.}
AI generated the entire presentation of this draft. We are revising it for readability. The characterization of the limiting problem for exchangeable instances with buyer weights was entirely human-directed, with AI carrying out the technical steps. We obtained upper and lower bounds on \(C^*\) with GPT-6 in October 2026. We chose to wait for a qualitative separation before publishing these numerical improvements. In light of the recent release of related papers, we are now sharing our current results.

\begingroup\linespread{.94}\selectfont
\paragraph{Acknowledgement.}
We gratefully acknowledge helpful discussions with Paul D\"utting, which substantially influenced the development of these results.

\subsection{Related work}

\paragraph{From adversarial to stochastic arrivals.}
Karp, Vazirani and Vazirani~\cite{KVV} proved that Ranking achieves the optimal ratio \(1-1/e\) for unweighted bipartite matching under adversarial arrivals. Feldman, Mehta, Mirrokni and Muthukrishnan~\cite{FMMM} showed that knowledge of an i.i.d.\ arrival distribution permits a better guarantee. Their \(0.67\) bound assumes integral expected arrival counts. This distinction matters for weighted matching as well. For example, Brubach, Sankararaman, Srinivasan and Xu~\cite{BSSX} obtained \(0.705\) for edge weights under that assumption. Our rates may be arbitrarily small.

Manshadi, Oveis Gharan and Saberi~\cite{MOS} sampled offline optima to guide online decisions and obtained \(0.702\) for unweighted matching with general rates. They also gave an upper bound of \(0.823\). Jaillet and Lu~\cite{JL} obtained \(0.706\) using a linear program. Huang and Shu~\cite{HS} developed the Poisson formulation and the natural linear program, obtaining \(0.711\) in the unweighted case and \(0.7009\) for weights on the \emph{offline} vertices. Huang, Shu and Yan~\cite{HSY} raised both guarantees to \(0.716\) using correlated choices among several neighbors.

\paragraph{The sharp unweighted ratio.}
Chierichetti et al.~\cite{CGPV} chose the length \(k\ge2\) of each list with probability \(1/[k(k-1)]\). The offline optimum can match almost every buyer, while an online algorithm loses a fraction approaching \(e^{1-e}\). Their distribution has unbounded support. Appendix~\ref{app:limits} derives the bound using finite truncations of this distribution.

D\"utting et al.~\cite[Theorem~1.1]{DFM} matched this bound for Poisson arrivals and for a fixed number of i.i.d.\ arrivals using scheduling with exponential job sizes. Xu~\cite{Xu} obtained the same guarantee using balanced flows, a stronger guarantee for integral rates and a proof of the offline identity by optional stopping.

\paragraph{Weights on offline vertices.}
For Poisson arrivals the same ratio follows immediately. Let \(b_i\) be the probability an optimal offline matching fills job \(i\). D\"utting et al.~\cite[Proposition~4.5, Lemma~2.4 and Corollary~H.3]{DFM} give a single policy filling each \(i\) with probability at least \((1-e^{1-e})b_i\). Multiply by the job weights and sum. Equivalently, scale rational weights to integers and split each job's reward into units paid together on its single match. Equal weights give tightness.

\paragraph{Weights on arriving vertices and edges.}
With free disposal, an algorithm may replace an assignment by a more profitable one. Huang et al.~\cite{HSY} obtained \(0.706\) for edge weights with this option.

Without free disposal, Yan~\cite{Yan} obtained \(0.645\) for edge weights with general rates, improved to \(0.650\) by Feng, Qiu, Wu and Zhou~\cite{FQWZ}. Yan~\cite{YanLP} placed the optimal ratio against the Jaillet--Lu linear program between \(0.662\) and \(0.663\). Only the lower bound carries over to the offline optimum, which can be smaller than the value of the program.

The \(0.703\) upper bound of Huang et al.~\cite[Theorem~29]{HSY} already uses buyer weights. Their example combines uniform pairs and triples, buyers who can take any job, and rare high-paying buyers with a single neighbor. Our sharp exchangeable example retains these features and varies payments within each degree. The two-population construction changes which jobs can appear together.

\paragraph{Prophet inequalities.}
One job gives the Poisson stopping problem of Allaart~\cite{Allaart}. For a fixed number of i.i.d.\ offers, Hill and Kertz~\cite{HK}, Kertz~\cite{Kertz} and Correa et al.~\cite{CFHOV} give a sharp universal ratio of about \(0.745\). A scalar equation also determines our guarantee in Section~\ref{sec:algorithm}. Here several jobs may compete for the same buyer.

\par\endgroup
\paragraph{Numerical verification.}
The proof for \(\alpha\) is analytic. We evaluate its defining equation numerically. For \(\gamma\) and the separation, the appendices give the numerical tests. We use interval enclosures, explicit bounds on floating-point errors and exact arithmetic.

\clearpage
\section{Model}\label{sec:model}

The offline vertices are \(m\) jobs indexed by \([m]=\{1,\ldots,m\}\). There are finitely many buyer types. Each type \(a\) arrives on \([0,1]\) according to an independent homogeneous Poisson process of rate \(\lambda_a>0\). Matching a buyer of type \(a\) to job \(i\) earns \(w_{ia}\ge0\), with zero for ineligible pairs. All rates and weights are known.

Write \(V\) for the supremum of expected reward over all online policies, including randomized ones, and \(B\) for the expected maximum weight of a matching after all arrivals have been observed. Then \(C^*=\inf_{B>0}V/B\). Restricting to instances in which all eligible edges of each type have a common weight gives \(C_{\rm B}\).

\paragraph{Time horizon.}
Any horizon \(T>0\) reduces to \([0,1]\) by dividing arrival times by \(T\) and multiplying all rates by \(T\). This preserves the information available to the algorithm, both expected rewards and exchangeability.

\paragraph{The offline identity.}
Give job \(i\) capacity \(z_i\) and buyer type \(a\) supply \(\lambda_a\). Let \(M(\lambda,z)\) be the value of the transportation problem
\begin{equation}\label{eq:transport}
  \max_{f\ge0}\ \sum_{i,a} w_{ia} f_{ia}
  \quad\text{subject to}\quad
  \sum_i f_{ia}\le\lambda_a,\qquad
  \sum_a f_{ia}\le z_i .
\end{equation}
For independent exponential random variables \(Z_i\) of mean one, the weighted Poisson--exponential identity of D\"utting, Feldman and Molina~\cite[Theorem~H.1]{DFM} gives
\begin{equation}\label{eq:dfm}
                    B=\E M(\lambda,Z).
\end{equation}
The identity replaces random buyer counts by deterministic supplies and unit job capacities by independent exponential capacities.

\paragraph{Exchangeability.}
We may discard zero-weight edges. Write \(\lambda(w)\) for the sum of rates of the types with payment vector \(w\), taking an empty sum to be zero. An instance is \emph{exchangeable} if, for every permutation \(\pi\) of the jobs,
\[
       \lambda(w_1,\ldots,w_m)=\lambda(w_{\pi(1)},\ldots,w_{\pi(m)})
       \qquad\text{for every }w\in\R_+^m .
\]
Equivalently, given its multiset of positive payments, each buyer assigns them uniformly to distinct jobs, independently of past arrivals. This follows by superposing the equal-rate Poisson streams for the permutations of \(w\). Conversely, splitting a stream by these random assignments gives the displayed equality.

With buyer weights, a buyer of degree \(k\) and given payment draws a uniform \(k\)-subset of jobs.

\paragraph{Market size.}
For either weight model let \(c_m\) be the infimum of \(V/B\) over all instances with \(m\) jobs and \(B>0\). Adding an isolated job changes neither \(V\) nor \(B\), so \(c_{m+1}\le c_m\). Hence
\[
        \lim_{m\to\infty} c_m=\inf_{m\ge1} c_m
        =\begin{cases}
           C_{\rm B} & \text{for buyer weights},\\
           C^* & \text{for edge weights}.
         \end{cases}
\]
For exchangeable instances an isolated job can break symmetry. So can taking independent copies, since buyers can use only jobs in their own copy. A single random relabeling may create dependence between arrivals. We give a separate argument in Section~\ref{sec:limit}.

\paragraph{Notation.}
We use \(v_+=\max(v,0)\). Time \(t\) always denotes time \emph{remaining}, so the process runs from \(1\) to \(0\). We explicitly indicate any change to elapsed time \(s=1-t\). In the exchangeable problem \(X,Y\) denote free fractions and \(x,y\) occupied fractions. Thus \(X'(t)\ge0\). We write \(P(t)\) for an online job price and \(\varphi(z)\) for an offline price on ranks.

\begin{proof}[Proof of Corollary~\ref{cor:iid}]
Fix any class in Table~\ref{tab:ratios} and let \(C\) be its Poisson ratio. The same argument works if both infima are restricted to a fixed number \(m\) of jobs.

For a given distribution let \(V_k,B_k\) be the online and offline values with exactly \(k\) draws. Compare \(n\) draws with a Poisson process of rate \(n\) and the same type distribution. Conditional on the count \(N=k\), the arrival times are independent of the types. Revealing \(k\) to the online policy can only help, so the Poisson values satisfy \(V\le\E V_N\) and \(B=\E B_N\).

We claim that
\[
 V_k\le\max(1,k/n)V_n,\qquad B_k\ge\min(1,k/n)B_n .
\]
For \(k>n\), run an optimal \(k\)-draw policy using the \(n\) real buyers in a uniformly chosen subset of positions. Simulate independent buyers in the remaining positions and set aside any jobs assigned to them. The policy sees an i.i.d.\ sequence independent of the subset, so the real buyers earn a fraction \(n/k\) of the expected reward. For \(k<n\), restricting the offline optimum on \(n\) draws to a uniform subset of \(k\) positions retains a fraction \(k/n\) in expectation. The other cases follow by ignoring extra buyers.

Put \(\delta=\E|N-n|/(2n)\le1/(2\sqrt n)\). Since \(\E N=n\), both \(\E(N-n)_+\) and \(\E(n-N)_+\) equal \(n\delta\). Hence
\[
 (1+\delta)V_n\ge V\ge CB\ge C(1-\delta)B_n .
\]
Thus every instance with \(n\) draws has ratio at least \(C(1-\delta)/(1+\delta)\).

Conversely, fix any Poisson instance with \(B>0\). Divide the horizon into \(n\) equal intervals and keep just the first buyer in each, inserting a buyer with no eligible job in an empty interval. These \(n\) offers are i.i.d.\ and preserve the weight restriction and any exchangeability. A policy for them can be run online in the original process, so its value is at most \(V\). Almost surely, for all sufficiently large \(n\) no interval contains two arrivals. The offline value therefore tends to \(B\) by bounded convergence, since each job earns at most the largest payment. The limit superior of the optimal i.i.d.\ ratios is at most \(V/B\). Taking the infimum over Poisson instances proves the claim.
\end{proof}

\section{The general algorithm}\label{sec:algorithm}

We prove Theorem~\ref{thm:alpha}. For \(0<c<1\), let \(S_c\) solve
\begin{equation}\label{eq:path}
 S_c(t)=1-\int_0^1\left(c-\int_0^t
                     \min\{1,S_c(s)/q\}\,ds\right)_+dq.
\end{equation}
Define \(\alpha\) by the single condition
\[
                         \int_0^1 S_\alpha(t)\,dt=\alpha .
\]
We will show that \(\alpha\) exists and is unique. The algorithm earns at least \(\alpha B\) on every finite instance. It uses the same function of time for all jobs and all instances.

\subsection{The policy}

Let \(S=S_\alpha\). We want jobs to be available independently, each with probability \(S(t)\). We may set aside a free job and never use it again. Call the remaining free jobs \emph{available}. We will make each available job leave this set at the same rate
\[
                            h(t)=S'(t)/S(t).
\]
Start with all jobs available. With available set \(\mathcal D\) and time \(t\) remaining, solve the transportation problem~\eqref{eq:transport} with job capacities \(h(t)\) on \(\mathcal D\) and zero elsewhere. Write \(f_{ia}\) for its optimal rates.
\begin{enumerate}
\item On a type \(a\) arrival, assign it to job \(i\) with probability \(f_{ia}/\lambda_a\). Reject with the remaining probability.
\item Set aside each available job \(i\) at rate \(h(t)-\sum_a f_{ia}\).
\end{enumerate}
The second rule can be implemented by thinning independent Poisson clocks with a common constant rate bounding \(h\). Only a single event can occur at a time, almost surely. The total rate of the transition \(\mathcal D\to \mathcal D\setminus\{i\}\) is \(h(t)\), independently of the other members of \(\mathcal D\). These are exactly the transition rates of independent removals. As \(S(1)=1\), the probability that a given job is available is \(\exp(-\int_t^1 h)=S(t)\). The optimization uses the current set and time only.

\subsection{Why reducing just one capacity works}

\begin{lemma}[Monotonicity at one job]\label{lem:monotone}
Choose an optimizer \(f(z)\) of \eqref{eq:transport} by breaking ties lexicographically in a fixed order of the edge flows. For fixed capacities at the other jobs, every \(f_{ia}(z)\) is nondecreasing in \(z_i\).

\end{lemma}
\begin{proof}
In the transportation network the source sends flow to buyer nodes through arcs of capacities \(\lambda_a\). Buyer nodes send flow to jobs, earning \(w_{ia}\) per unit, and jobs send flow to the sink through arcs of capacities \(z_i\). Add an unbounded arc from sink to source to make the flow a circulation. Increase the capacity of the arc from job \(i\) to the sink. Decompose the difference of the two optimal circulations into simple directed cycles, orienting each change by its sign. A cycle that does not use the increased arc in the forward direction could be added in small amount to the old optimum and subtracted from the new one. One change would improve either the reward or the tie breaking. Thus each cycle enters job \(i\) along a buyer edge and leaves along the increased arc. None decreases a buyer's flow to \(i\).
\end{proof}

Use the optimizer from Lemma~\ref{lem:monotone}. Draw \(t\) uniformly on \([0,1]\), independently of \(Z\), and set
\(\mathcal D=\{i:e^{-Z_i}\le S(t)\}\). This has the law of the available set at \(t\). Suppose we can construct \(\widetilde Z_i\le Z_i\) from \(Z_i,t\) alone, zero for \(i\notin \mathcal D\), with
\begin{equation}\label{eq:trunc}
 \E[\widetilde Z_i\mid t,\mathcal D]\le h(t),\qquad
 \Prob(\widetilde Z_i>z)=\alpha e^{-z}\quad(z\ge0).
\end{equation}
In the offline optimum reduce just the capacity of job \(i\) to \(\widetilde Z_i\) and keep the flows into that job. Do this separately for each \(i\). By monotonicity the resulting flows together respect every buyer supply. Conditional on \(t,\mathcal D\), their means also respect the job limits by~\eqref{eq:trunc}. They are feasible for the algorithm's transportation problem.

Now \(\widetilde Z_i\) is independent of \(Z_{-i}\) and is distributed as a fresh exponential with probability \(\alpha\) and zero otherwise. Since no flow enters a job of zero capacity,
\[
                 \E f_{ia}(\widetilde Z_i,Z_{-i})=\alpha\,\E f_{ia}(Z).
\]
Summing with weights \(w_{ia}\) gives \(\alpha B\) by~\eqref{eq:dfm}. The algorithm maximizes the reward rate at each time and state, so it earns at least this much.

\subsection{Choosing the capacities}

In \eqref{eq:path} the map on the right takes values in \([1-c,1]\). On this interval each \(s\mapsto\min(1,s/q)\) is Lipschitz with constant \(1/(1-c)\). The difference of two outputs at \(t\) is at most that constant times the integral of the input difference in absolute value up to \(t\). Successive substitution therefore converges by the exponential series, gives uniqueness and shows continuous dependence on \(c\) in \((0,1)\). The map is increasing in the input and decreasing in \(c\), so \(\int_0^1 S_c-c\) is strictly decreasing. The bounds \(1-c\le S_c(t)\le 1-c+t\) give opposite signs below \(1/2\) and above \(3/4\).

For \(S=S_\alpha\) write
\[
 I_q(t)=\int_0^t\min(1,S(s)/q)\,ds .
\]
Since \(I_q(1)\ge I_1(1)=\alpha\), we have \(S(1)=1\). Also \(0\le S'\le1\) almost everywhere, so \(h\le 1/(1-\alpha)\). Let \(L(t)\) be the length of the initial interval of \(z\ge0\) with \(I_{e^{-z}}(t)<\alpha\), possibly zero or infinite. Put
\[
                   \widetilde Z_i=\ind_{\{i\in \mathcal D\}}\min(Z_i,L(t)).
\]
For \(q=e^{-z}\), the two conditions \(Z_i>z\) and \(i\in \mathcal D\) hold together with probability \(\min(q,S(t))\). Consequently
\[
 \Prob(\widetilde Z_i>z\mid t)=\ind_{\{I_q(t)<\alpha\}}\min(q,S(t)).
\]
Integrating in \(t\) gives \(q\min(I_q(1),\alpha)=q\alpha\). For \(i\in \mathcal D\), the conditional tail is divided by \(S(t)\), since the other jobs are independent. Integrating it and substituting \(q=e^{-z}\) gives
\begin{align*}
 \E[\widetilde Z_i\mid t,\mathcal D]
 &=\frac{1}{S(t)}\int_0^\infty \ind_{\{I_{e^{-z}}(t)<\alpha\}}\min(e^{-z},S(t))\,dz\\
 &=\frac{1}{S(t)}\int_0^1
        \ind_{\{I_q(t)<\alpha\}}\min(1,S(t)/q)\,dq
       =\frac{S'(t)}{S(t)} .
\end{align*}
The last equality follows from \eqref{eq:path} almost everywhere. This proves~\eqref{eq:trunc} and the guarantee \(\alpha B\).

\paragraph{Numerical evaluation.} Up to \(t=c\), no integral in~\eqref{eq:path} exceeds \(c\). Thus \(S_c'=S_c(1-\log S_c)\) there and
\[
              S_c(t)=\exp\!\big(1-[1-\log(1-c)]e^{-t}\big).
\]
Only the interval \([c,1]\) requires numerical integration. Bisection gives \(\alpha\simeq0.70042\). \hfill\(\square\)

\section{The tight ratio for exchangeable instances}\label{sec:uniform}

Let \(e_m^{\rm B}\) and \(e_m^{\rm E}\) denote the infima of \(V/B\) over exchangeable instances with \(m\) jobs, for buyer and edge weights respectively. We prove the following bounds for every \(m\ge1\),
\begin{equation}\label{eq:finiteorder}
 \frac{10^{-6}}{\sqrt m}\le e_m^{\rm E}-\gamma
       \le e_m^{\rm B}-\gamma\le\frac{1}{\sqrt m}.
\end{equation}
Thus the infimum over all sizes is \(\gamma\) in both models. We do not need monotonicity in \(m\).

The proof uses the fraction of free jobs as its only online state. Section~\ref{sec:limit} describes how to work with a deterministic fraction even for finitely many jobs. Section~\ref{sec:sharp} finds the worst distribution of buyer types and turns it into finite examples. Section~\ref{sec:exchange} reduces edge weights to buyer weights. The estimates for finite \(m\) in Appendix~\ref{app:finite} use only the buyer analysis and the general algorithm.

\subsection{A comparison for every market size}\label{sec:limit}

From now on rates and rewards are per job unless specified otherwise. Group buyers by their multiset of positive payments. Type \(a\) arrives at total rate \(m\lambda_a\). Its payments \(w_{a1}\ge\cdots\ge w_{ak_a}\) go to a fresh uniform ordered sample of distinct jobs. This is exactly the representation in Section~\ref{sec:model}.

\paragraph{Offline capacities.}
The ranks \(U_i=e^{-Z_i}\) are independent uniforms. Thus even a sample of distinct jobs sees independent ranks. Per job the expected capacity of ranks in \([0,u]\) is \(F(u)\), and that of the last \(z\) fraction of ranks is \(\overline F(z)\), where
\begin{equation}\label{eq:F}
 F(u)=\int_0^u-\log v\,dv=u(1-\log u),\qquad
 \overline F(z)=1-F(1-z)=z+(1-z)\log(1-z).
\end{equation}
We use the continuous values at the endpoints. In the examples we sort the actual capacities and compare them directly with these integrals.

\paragraph{Online offers.}
At free fraction \(u\), the hit probability in \(k\) independent draws is \(G_k(u)=1-(1-u)^k\). We use this formula for the upper bound, sampling with replacement and merging repeated names. For the lower bound we draw distinct names and account for fluctuations in availability. For \(m\ge1900\), put \(L_m=\lceil6\log m\rceil\) and define
\[
 \widehat G_0(u)=0,\qquad
 \widehat G_k(u)=1-c_h(1-u)^h,\qquad
 h=\min(k,L_m),\qquad c_h=\frac{m^h}{(m)_h},
\]
where \((m)_h=m(m-1)\cdots(m-h+1)\). The floor \(u\ge.298\) lies just below \(1-\gamma\simeq.29869\), leaving room to sell a fraction \(.7014\) of the jobs. We truncate at \(L_m\) since the miss probability in that many independent draws is at most \(.702^{L_m}=o(m^{-2})\). In our comparison the best offer is at position \(j\) with probability \(d_j(u)=\widehat G_j(u)-\widehat G_{j-1}(u)\), nonnegative since \(L_m/m<.043\) and \(1-u\le.702\).

The deterministic problem is to accept or reject each such offer. Let \(q_{aj}(t)\) be the probability per arrival of a sale at position \(j\), including the probability of the offer. Its value \(V\) is given by
\begin{equation}\label{eq:fluid}
\begin{aligned}
 V&=\sup\int_0^1\sum_{a,j}\lambda_a w_{aj}q_{aj}(t)\,dt,\\
 X(1)&=1,\quad X'(t)=\sum_{a,j}\lambda_a q_{aj}(t),\quad X(t)\ge .298,\quad
 0\le q_{aj}(t)\le d_j(X(t)).
\end{aligned}
\end{equation}

\paragraph{An extra type for the reduction.}
To replace offline assignments lost by shortening lists in Section~\ref{sec:exchange}, we allow \emph{special buyers}. Each has a single payment and always makes an offer, even when no job is free. Offline we keep the finite transportation problem for ordinary buyers. We may add special assignments up to their rates if their mass plus the expected ordinary mass is at most one. Denote the optimum by \(B^+\). It is attained since the feasible allocations form a weak-* compact set (test the capacity constraints against all nonnegative integrable functions), and expected mass and reward are continuous in this topology. Without special buyers \(B^+\) equals the actual offline value per job.

\begin{lemma}[Finite comparison]\label{lem:scalarbuy}
For \(m\ge1900\), with buyer weights and with special buyers allowed, the deterministic problem satisfies
\[
                   V\ge c_m^+ B^+,\qquad c_m^+=\gamma+\frac{10^{-6}}{\sqrt m}.
\]
Without special buyers, the true online value per job is at least the deterministic value for arbitrary edge weights.
\end{lemma}

Appendix~\ref{app:finite} bounds the chance of missing a prefix by the factorial moments of the number of sales. Offline, taking the cheaper of two cuts before averaging over the capacities gives the gain above \(\gamma\). For \(m\le1900\), Appendix~\ref{sec:small} directly gives \(.70132>c_m^+\) for edge weights.

\subsection{The sharp constant for buyer weights}\label{sec:sharp}

We prove Theorem~\ref{thm:gamma}. First we ask which fractions of the buyers of each type can be served offline. Then we ask how much of each fraction we can guarantee online. We will choose the payments last.

\paragraph{Which fractions can be served offline?}

If the offline allocation serves a fraction \(Q\) of a type with \(k\) choices, write \(Q=Q_k(v)=1-v^k\). This defines its \emph{cutoff} \(v\). Here \(k\) is the number of draws, also called the degree. In the lower bound the draws are distinct. Write \(\nu_k\) for the rate measure at degree \(k\), so a type of rate \(\lambda\) contributes mass \(\lambda\) at its cutoff. Discard zero requests. Complete the total requested mass to one by adding a flexible request of size
\(R=1-\sum_k\int Q_k(v)\,d\nu_k(v)\). This can be fictitious.

Consider the ranks above \(1-z\). Their expected capacity is \(\overline F(z)\). At most \(1-z^k\) of a type can be assigned elsewhere. Thus the unused capacity in this test must be nonnegative for every \(z\),
\begin{equation}\label{eq:cuts}
 H_\nu(z)=\overline F(z)-\sum_k\int(z^k-v^k)_+\,d\nu_k(v)\ge0,
 \qquad 0\le z\le1 .
\end{equation}
In particular \(H_\nu(1)=R\). We call \(\nu\) feasible if it has finite total rate and satisfies~\eqref{eq:cuts}. The reserve \(R\) is then determined by \(\nu\).

Conversely, these inequalities suffice on any finite partition of the ranks, using independent draws and the integrated capacity in each bin. This is the allocation we use to build examples in Appendix~\ref{app:limits}.

\begin{lemma}[Allocation by ranks]\label{lem:rank}
On every such partition a feasible law of finite support admits a flow serving all the requested fractions and the reserve, which can use any bin.
\end{lemma}
\begin{proof} Give each type a source arc of capacity its requested mass. From the type send flow to each possible list of bins, up to its rate times the probability of that list. Each list may send flow to any bin it hits, and the bins have their rank capacities. Flexible flow may enter any bin. In a cut, fix the bins on the source side and let \(z\) be their total length. Their capacity is at least \(\overline F(z)\), the capacity of the rightmost interval of that length. For each type the cut also pays at least the smaller of its requested mass and its rate times \(1-z^k\). The flexible arc contributes its full mass if \(z<1\). Thus~\eqref{eq:cuts} gives every max-flow inequality. \end{proof}
For continuously varying payments, first round them down and group equal payments at each degree. Use the average requested fraction \(Q\) in each group. This preserves the cuts by convexity of \((Q-1+z^k)_+\) in \(Q\) and preserves the reward at the rounded payments.

\paragraph{Scheduling the requests.}

For now use independent draws, so the hit probabilities in the deterministic problem are \(G_k\), with no floor on the free fraction. We return to \(\widehat G_k\) in Appendix~\ref{app:finite}.

Fix a trial fraction \(0<c<1\). If the fraction of occupied jobs at remaining time \(t\) is \(y(t)\), put
\[
  A_k^y(t)=\int_0^t(1-y(s)^k)\,ds .
\]
This is the most that a buyer with \(k\) choices can be served in the final \(t\) units of time, per unit rate. The amount of its target \(cQ_k(v)\) that has to be served earlier is at least \([cQ_k(v)-A_k^y(t)]_+\). This suggests the equation
\begin{equation}\label{eq:phi}
 y(t)=\Phi_\nu(y)(t)
 = R(c-t)_+ + \sum_k\int[cQ_k(v)-A_k^y(t)]_+\,d\nu_k(v).
\end{equation}
It has a unique solution in \([0,c]\), by the same iteration as in Section~\ref{sec:algorithm}. The powers have uniformly bounded derivatives on \([0,c]\). The solution decreases from \(y(0)=c\).

\begin{lemma}[Scheduling by deadlines]\label{lem:deadline}
We can serve a fraction \(c\) of each request in the deterministic problem if
\begin{equation}\label{eq:area}
                  \int_0^1 y(t)\,dt\le1-c .
\end{equation}
The same statement holds with \(\widehat G_k\) in place of \(G_k\) throughout, provided \(1-c\ge .298\).
\end{lemma}
\begin{proof}
Indeed, either hit probability at free fraction \(1-y\) is at least \(1-y\). Thus the area bound gives \(A_k^y(1)\ge c\) for every degree. Let \(T_k(v)\) be the time satisfying \(A_k^y(T_k(v))=cQ_k(v)\). Serve each type at its hit probability per unit arrival rate whenever \(t<T_k(v)\), rejecting it earlier in real time. Serve the reserve when \(t<c\). Differentiating~\eqref{eq:phi} shows that the fraction occupied at \(t\) is \(y(t)\) if the reserve is included. Omitting the fictitious reserve only reduces occupancy. The chance of a hit therefore suffices, and we can reject a suitable fraction of hits to obtain the prescribed rates. The guarantee holds for every choice of buyer payments.
\end{proof}

We can now state the characterization. For each \(c\) and each feasible \(\nu\) of finite support let \(y_{\nu,c}\) solve~\eqref{eq:phi}. Then
\begin{equation}\label{eq:gamma}
 \gamma=\max\left\{c\in(0,1):\ \sup_\nu \int_0^1 y_{\nu,c}(t)\,dt\le1-c\right\}
          \simeq 0.70131 .
\end{equation}
We next explain why the test is sharp and why its boundary value also bounds the competitive ratio.

\paragraph{The distribution giving equality.}

\begin{figure}[!ht]
\centering
\begin{tikzpicture}[font=\footnotesize,line cap=round]
\begin{scope}[x=12.4cm,y=3.12cm]
\node[anchor=west,text=ink,font=\small\bfseries] at (-.041,1.27) {Cumulative rate per job};
\foreach \y in {.5,1}{
 \draw[graytext!25] (0,\y)--(.50,\y);
 \node[left,graytext] at (0,\y) {\(\y\)};}
\draw[graytext] (0,1.1)--(0,0)--(.5,0);
\foreach \x in {0,.1,.2,.3,.4,.5}
 \node[below,graytext] at (\x,0) {\(\x\)};
\node[text=ink] at (.25,-.25) {Cutoff \(v\)};
\draw[accent,line width=1.25pt] plot coordinates {
  (0.00000,0.00000) (0.01160,0.01166) (0.02319,0.02346) (0.03479,0.03541)
  (0.04638,0.04749) (0.05798,0.05973) (0.06957,0.07211) (0.08117,0.08465)
  (0.09276,0.09735) (0.10436,0.11022) (0.11595,0.12325) (0.12755,0.13645)
  (0.13915,0.14983) (0.15074,0.16339) (0.16234,0.17714) (0.17393,0.19108)
  (0.18553,0.20522)
};
\draw[accent,line width=1.25pt] plot coordinates {
  (0.18553,0.20522) (0.18842,0.21465) (0.19131,0.22383) (0.19420,0.23277)
  (0.19709,0.24148) (0.19998,0.24998) (0.20287,0.25826) (0.20576,0.26634)
  (0.20865,0.27423) (0.21154,0.28194) (0.21443,0.28947) (0.21732,0.29683)
  (0.22021,0.30402) (0.22310,0.31107) (0.22599,0.31796) (0.22888,0.32471)
  (0.23177,0.33132)
};
\draw[accent,line width=1.25pt] plot coordinates {
  (0.23177,0.33132) (0.23622,0.35929) (0.24066,0.38541) (0.24511,0.40982)
  (0.24955,0.43266) (0.25400,0.45405) (0.25845,0.47409) (0.26289,0.49290)
  (0.26734,0.51055) (0.27178,0.52714) (0.27623,0.54274) (0.28067,0.55742)
  (0.28512,0.57125) (0.28956,0.58428) (0.29401,0.59657) (0.29845,0.60817)
  (0.30290,0.61912)
};
\draw[accent,line width=1.25pt] plot coordinates {
  (0.30290,0.61912) (0.31299,0.67351) (0.32308,0.71832) (0.33317,0.75525)
  (0.34326,0.78569) (0.35336,0.81075) (0.36345,0.83136) (0.37354,0.84826)
  (0.38363,0.86207) (0.39372,0.87332) (0.40381,0.88241) (0.41390,0.88972)
  (0.42399,0.89552) (0.43409,0.90008) (0.44418,0.90360) (0.45427,0.90626)
  (0.46436,0.90821)
};

\foreach \x/\y in {.18553/.20522,.23177/.33132,.30290/.61913,.46436/.90821}
 \fill[accent] (\x,\y) circle (1.45pt);
\foreach \x/\y/\k in {.077/.20/1,.185/.366/2,.240/.57/3,.358/.930/4}
 \node[accent] at (\x,\y) {\(\k\)};
\draw[rust,line width=1.7pt] (.46436,.90821)--(.46436,1.03477);
\node[rust,anchor=east] at (.462,1.048) {\(73\)};
\end{scope}
\begin{scope}[shift={(8cm,0)},x=6.2cm,y=3.12cm]
\node[anchor=west,text=ink,font=\small\bfseries] at (-.082,1.27) {Fraction of free jobs};
\foreach \y in {.5,1}{
 \draw[graytext!25] (0,\y)--(1,\y);
 \node[left,graytext] at (0,\y) {\(\y\)};}
\draw[graytext] (0,1.1)--(0,0)--(1,0);
\foreach \x in {0,.2,.4,.6,.8,1}
 \node[below,graytext] at (\x,0) {\(\x\)};
\node[text=ink] at (.5,-.25) {Time remaining \(t\)};
\draw[rust,densely dashed] (.70131,0)--(.70131,.91099);
\node[rust,anchor=west] at (.71,.52) {\(\gamma\)};
\draw[accent,line width=1.25pt] plot coordinates {
  (0.00000,0.29869) (0.01250,0.30699) (0.02500,0.31542) (0.03750,0.32398)
  (0.05000,0.33265) (0.06250,0.34145) (0.07500,0.35036) (0.08750,0.35939)
  (0.10000,0.36854) (0.11250,0.37780) (0.12500,0.38718) (0.13750,0.39667)
  (0.15000,0.40627) (0.16250,0.41598) (0.17500,0.42579) (0.18750,0.43571)
  (0.20000,0.44574) (0.21250,0.45586) (0.22500,0.46609) (0.23750,0.47641)
  (0.25000,0.48683) (0.26250,0.49734) (0.27500,0.50795) (0.28750,0.51864)
  (0.30000,0.52943) (0.31250,0.54030) (0.32500,0.55125) (0.33750,0.56228)
  (0.35000,0.57340) (0.36250,0.58459) (0.37500,0.59586) (0.38750,0.60721)
  (0.40000,0.61862) (0.41250,0.63011) (0.42500,0.64166) (0.43750,0.65328)
  (0.45000,0.66497) (0.46250,0.67672) (0.47500,0.68853) (0.48750,0.70040)
  (0.50000,0.71233) (0.51250,0.72431) (0.52500,0.73635) (0.53750,0.74844)
  (0.55000,0.76058) (0.56250,0.77278) (0.57500,0.78502) (0.58750,0.79731)
  (0.60000,0.80965) (0.61250,0.82203) (0.62500,0.83446) (0.63750,0.84693)
  (0.65000,0.85944) (0.66250,0.87199) (0.67500,0.88458) (0.68750,0.89721)
  (0.70000,0.90988) (0.71250,0.92117) (0.72500,0.93225) (0.73750,0.94264)
  (0.75000,0.95041) (0.76250,0.95797) (0.77500,0.96317) (0.78750,0.96722)
  (0.80000,0.97128) (0.81250,0.97526) (0.82500,0.97817) (0.83750,0.98068)
  (0.85000,0.98320) (0.86250,0.98572) (0.87500,0.98823) (0.88750,0.99051)
  (0.90000,0.99254) (0.91250,0.99432) (0.92500,0.99585) (0.93750,0.99713)
  (0.95000,0.99818) (0.96250,0.99898) (0.97500,0.99955) (0.98750,0.99989)
  (1.00000,1.00000)
};
\node[accent] at (.33,.815) {\(X(t)\)};
\fill[accent] (0,.29869) circle (1.5pt);
\node[anchor=north west,accent] at (.01,.295) {\(1-\gamma\)};
\end{scope}
\end{tikzpicture}
\caption{The distribution giving equality and its online path. The numbers on the left give the list lengths. The interval for length 73 appears vertical at this scale. On the right, time runs from right to left as jobs are filled.}
\label{fig:law}
\end{figure}
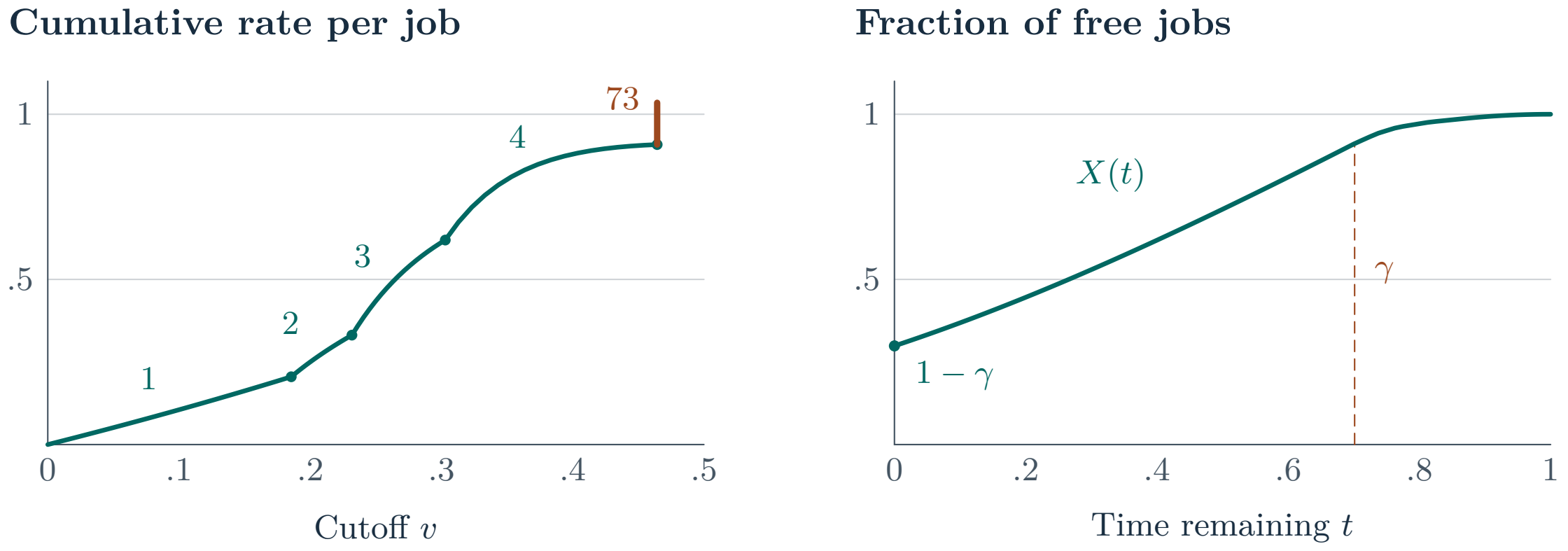

Consider a particular law \(\mu\) and a value \(c=\gamma\) for which \eqref{eq:area} is tight. Write \(x=\Phi_\mu(x)\), \(X=1-x\), \(H=H_\mu\) and \(\lambda^*_k=\int d\mu_k\). Use \(A_k=A_k^x\) and \(T_k(v)=A_k^{-1}(\gamma Q_k(v))\) for this path. Its boundary conditions are
\[
             x(0)=\gamma,\qquad A_1(1)=\gamma,\qquad x(1)=0 .
\]
The table lists the cutoff intervals with positive density. Its entries are rounded. Figure~\ref{fig:law} shows the cumulative rates and the corresponding path.
\begin{center}
\begin{tabular}{@{}ccl@{\qquad}r@{}}
\toprule
Degree & Left end & Right end & Rate per job\\
\midrule
 \(1\) & \(0\) & \(r_1\simeq .18553\)& .20522\\
 \(2\) & \(r_1\) & \(r_2\simeq .23177\)& .12610\\
 \(3\) & \(r_2\) & \(r_3\simeq .30290\)& .28781\\
 \(4\) & \(r_3\) & \(a\simeq .46436\)& .28908\\
 \(73\) & \(a\) & \(\eta\simeq .46436\)& .12656\\
 \midrule
 Flexible & \multicolumn{2}{l}{Full request}& \(8.18\cdot10^{-6}\)\\
\bottomrule
\end{tabular}
\end{center}
\paragraph{Why degree 73?}
Degrees 1 through 4 use all the capacity in the cuts up to \(a\). The last interval keeps them tight up to \(\eta\) and allows two further tangencies at \(b\) and \(z_D\). To see which degree can do this optimally, Appendix~\ref{app:reference} compares its online contribution with the cost of the capacity it uses. For \(k\ge12\) the normalized difference \(-D_k(\eta)/z_D^k\) increases strictly up to 73 and decreases strictly afterwards. Only 73 gives equality in that range. The lower degrees are checked separately.

The endpoints for degree 73 agree to the precision shown, but \(1.4\cdot10^{-22}<\eta-a<1.6\cdot10^{-22}\). Replacing this interval by a point mass would change the equations. On the whole interval \([0,\eta]\) the capacity constraint is tight. Differentiating \(H=0\) on the interval for \(k\) gives the cumulative rate there,
\begin{equation}\label{eq:rate}
   \mu_k([0,z])=
   \frac{-\log(1-z)-\sum_{j<k} j \lambda^*_j z^{j-1}}{kz^{k-1}} .
\end{equation}
For \(k=73\) the denominator is so small that even this short interval carries substantial mass. The cumulative rate is zero before the interval and \(\lambda^*_k\) afterwards. There are two further points \(b,z_D\) where \(H=H'=0\), with \(b\simeq .68119\) and \(z_D\simeq .99999\).

Let \(P(t)\) be the price of a free job in the online problem. It is the increasing solution with \(P(0)=0\) of
\begin{equation}\label{eq:price}
 P'(t)=1+\sum_k k x(t)^{k-1}
           \int [P(T_k(v))-P(t)]_+\,d\mu_k(v).
\end{equation}
This determines \(P'\) by a linear integral equation running from \(t=1\) to \(0\), since a positive difference equals \(\int_t^{T_k(v)}P'(s)\,ds\). Write \(\beta=P'\).

\paragraph{Why no other distribution does worse.}
Appendix~\ref{app:reference} constructs the distribution in the table with \(\int x=1-\gamma\). It also gives a price \(\varphi(z)\) on the offline constraints. At the reference path \(x\), every other feasible law of finite support loses a strictly positive amount \(L\) when the difference in~\eqref{eq:phi} is weighted by \(P'\).

Can the change in the path offset this loss? If the new path had area at least \(1-\gamma\), a common upper bound on the two paths would force them to be close in integral. Proposition~\ref{prop:global} uses the price equations to bound the resulting gain strictly below \(L\). The same comparison leaves room for the error in the finite hit probabilities, thanks to the second offline cut.

Conversely, approximate the distribution in the table by averaging requests on successively finer cutoff intervals as in Lemma~\ref{lem:rank}. The paths converge uniformly by the integral equation and Gronwall's inequality, since averaging changes each positive part by at most the oscillation of \(Q_k\) on the interval. Thus the supremum at \(\gamma\) equals \(1-\gamma\). Increasing \(c\) increases the paths weakly by iteration and decreases \(1-c\) strictly. This proves~\eqref{eq:gamma}.

\paragraph{From the distribution to payments.}

Here is the matching upper bound. Pay \(P(T_k(v))\) for a buyer of degree \(k\) and cutoff \(v\), and \(P(\gamma)\) for a flexible buyer. At each job add a private stream of rate \(\sigma\) paying \(1/\sigma\). Counting one per job for these streams, the rank allocation has nominal reward
\[
           B_*=1+R P(\gamma)+\sum_k\int Q_k(v)P(T_k(v))\,d\mu_k(v).
\]
Draw names with replacement. Lemma~\ref{lem:transfer} gives an upper bound valid for the actual free fraction at every market size. It is \(P(1)\) plus the integral of the pointwise maximum over \(u\in[0,1]\) of
\begin{equation}\label{eq:tangent}
 (1-P'(t))u+
 \sum_k G_k(u)\int[P(T_k(v))-P(t)]_+\,d\mu_k(v)
       +R[P(\gamma)-P(t)]_+ .
\end{equation}
Here \(u\) in the first term accounts for the private buyers. For each \(t\), this expression is concave in \(u\). Its derivative at \(u=X(t)\) is zero by \eqref{eq:price}, so it is maximized there.

At \(X\) we can undo the integration by parts. By~\eqref{eq:phi},
\[
          X'=R\ind_{\{t<\gamma\}}+\sum_k G_k(X)\mu_k\{T_k>t\}.
\]
The charges therefore cancel the subtractions in the positive parts. The private buyers contribute \(\int X=\gamma\), the flexible buyers contribute \(\gamma R P(\gamma)\), and a buyer of degree \(k\) contributes \(P(T_k)A_k(T_k)=\gamma Q_k P(T_k)\) per unit rate. The upper bound is exactly \(\gamma B_*\).

All the deadlines on the support are at least \(\gamma\), and the price bounds in Appendices~\ref{app:global} and~\ref{sec:cutpair} give \(P(\gamma)>.976\) and \(W=P(1)<1.31\). Hence \(B_*\ge1.976\), since the ordinary requests and the reserve sum to one. With grid width \(\delta\), Lemma~\ref{lem:transfer} gives
\[
 V_{\rm online}\le\gamma B_*,\qquad
 B\ge B_*-\delta-(W+1/2)\sigma-W/\sqrt m .
\]
Choose \(\delta=\sigma=.001/\sqrt m\). For each \(m\ge2\) this single finite instance gives
\[
 e_m^{\rm B}-\gamma
 \le\frac{.665\,\gamma}{\sqrt m-.665}\le\frac1{\sqrt m}.
\]
For \(m=1\) the upper bound is immediate. The reverse bound for buyer weights follows from Lemma~\ref{lem:scalarbuy} and Appendix~\ref{sec:small}. This proves Theorem~\ref{thm:gamma}. \hfill\(\square\)

\subsection{From buyer weights to edge weights}\label{sec:exchange}\label{sec:finiteedge}

Fix \(m\ge1900\) and put \(c=c_m^+\). We prove \(V\ge cB^+\)
for ordinary lists with edge weights in the deterministic problem.
A later position matters only when the earlier jobs are taken.
This happens most often near the end, when a free job is cheap.
We use this fact to replace each list by a random prefix paying
its highest value.

\paragraph{A worst violation.}
Suppose \(V-cB^+<0\). Scale the highest payment to one and add a
small positive rate of singletons paying one. The violation persists
since the additional reward is at most the added rate. These
singletons will make the online price strictly increasing.

Minimize \(V-cB^+\) over the following choices. Split each original
rate arbitrarily among the original list and its nonempty prefixes.
Allow all payments in \([0,1]\), in decreasing order on each original
list. Require all its prefixes to pay the original top payment
throughout. Allow one special type of rate at most one. Keep the added singleton rate fixed and its payment at least
as high as every other payment, including the special one.

A minimum exists by compactness. Both values are continuous
in payments, and removing rate \(\varepsilon\) costs at most \(\varepsilon\).
Online, the remaining sale rates per type are still attainable
because the free fraction only increases. Taking the best offers
first at a prescribed sale fraction \(q\) realizes
\(\min(q,\widehat G_j(u))\) sales per unit rate in every prefix \(j\),
so revenue on the retained buyers can only improve.
At the negative minimum the added singletons pay one by homogeneity.

\begin{lemma}[Online prices]\label{lem:onlineprice}
Let \(R_z(u)\) be the rate of available offers above \(z\), summing
the rate of each list times \(\widehat G_j(u)\) for its number \(j\)
of positions above \(z\), and including special offers. Write
\[
 \Psi(u,z)=\int_z^\infty R_v(u)\,dv,\qquad
 \pi_h(u)=\inf\{z\ge0:\Psi(u,z)\le h\}.
\]
At the floor \(u_0=.298\), the bound
\[
                      V\le h+\int_{u_0}^1\pi_h(u)\,du
\]
holds for every \(h>0\). At the minimum some \(h>0\)
attains equality. In units making \(h=1\), the optimal rule takes the
best available payment above \(P(t)=\pi_1(X(t))\), where
\begin{equation}\label{eq:exprice}
 X(1)=1,\quad \Psi(X,P)=1,\quad X'=R_P(X),\quad P'=\Psi_u(X,P).
\end{equation}
The price is strictly increasing and concave in remaining time.
\end{lemma}

\begin{proof}
Charge \(\pi_h(u)\) for each sale. Surplus per unit time is at most
\(h\) and the total charge is at most the price integral.
Starting at one, sell above this price while it is positive, stopping
at the floor if reached first. This takes time
\[
          \int_{\{u\in[u_0,1]:\,\pi_h(u)>0\}}
                 \frac{du}{R_{\pi_h(u)}(u)}.
\]
The duration is continuous for \(0<h<\Psi(1,0)\). Indeed the added
singletons make \(\Psi\) strictly increasing in \(u\) wherever positive.
Thus the positive price increases strictly, crossing only finitely many
payments, and the denominator is at least \(h\) divided by the highest
payment. The duration tends to zero at the upper endpoint. As
\(h\downarrow0\) it tends to the time needed to reach the floor selling
only at the highest payment. This must exceed one, since otherwise
the ratio is at least \(1-u_0>.7014>c\). Thus some \(h\) gives unit
duration and both bounds are attained. Divide payments by \(h\).
Differentiating \(\Psi(X,P)=1\) between crossings gives~\eqref{eq:exprice}.
Concavity follows since \(\Psi_u\) is nonincreasing in both arguments.
\end{proof}

After rescaling, the payment cap and the highest payment both equal
\(W=1/h\), and \(P(1)<W\) since \(\Psi(1,P(1))=1\). Rescaling
the entire family multiplies its objective by the same factor.

\begin{lemma}[Varying payments or rates]\label{lem:variation}
Change payments or rates linearly in a parameter \(\varepsilon\ge0\), starting
at the minimum and respecting the constraints above. Write \(\Psi_\varepsilon\)
for the new surplus and \(B_\varepsilon\) for the reward of a feasible offline
allocation with \(B_0=B^+\). If the right derivative of \(B_\varepsilon\) exists at zero, then
\begin{equation}\label{eq:extest}
 \int_0^1\dot\Psi(X(t),P(t))\,dt\ge c\dot B .
\end{equation}
The inequality also allows several special types in the variation.
\end{lemma}

\begin{proof}
Even with several special types, the online value minus \(cB_\varepsilon\)
is at least the minimum. Reduce their rates to the amounts assigned
offline, then combine them into one type paying their weighted
average. Its rate is at most one. This preserves the assigned
reward, and online the separate types can imitate the combined
type by thinning and ignoring their labels.

Use the upper bound in Lemma~\ref{lem:onlineprice} at height one.
It is tight at \(\varepsilon=0\). Denote its inverse price by \(\pi_\varepsilon^*(u)\).
Where the initial price is positive and avoids payment levels,
implicit differentiation gives
\[
  \dot\pi^*(u)=
  \frac{\dot\Psi(u,\pi_1(u))}{R_{\pi_1(u)}(u)},\qquad
  \int_{u_0}^1\dot\pi^*(u)\,du=\int_0^1\dot\Psi(X(t),P(t))\,dt .
\]
Here the derivative vanishes inside the zero region and we used
\(du=R_P(X)\,dt\) on the positive region. The inverse prices move
by at most a constant times \(\varepsilon\), since the change in surplus is
uniformly of that order and the offer rate exceeds \(1/(2W)\)
where surplus exceeds \(1/2\). Thus we may differentiate under the
integral. The right derivative of the upper bound minus \(cB_\varepsilon\)
is nonnegative, proving~\eqref{eq:extest}.
\end{proof}

\paragraph{Sales above a threshold.}
Decrease every payment above \(z\ge0\) by the same small \(\varepsilon\),
keeping an optimal offline allocation. This preserves all payment
orders. The negative derivatives in~\eqref{eq:extest} count the
sales above \(z\), so
\begin{equation}\label{eq:thresholdcount}
 \text{online mass sold above }z \ \le\ c\,\text{offline mass sold above }z .
\end{equation}
At \(z=0\) this gives \(1-X(0)\le c\), so the floor is slack and
\(P(0)=0\). Put \(\bar P_c=c^{-1}\int_0^c P(t)\,dt\).
Appendix~\ref{app:moment} uses~\eqref{eq:thresholdcount} to show
\begin{equation}\label{eq:exmoment}
     \int_0^1(\bar P_c-P(t))d_j(X(t))\,dt>0
                    \qquad(2\le j\le L_m).
\end{equation}
Thus the average price when the first available job is in position
\(j\) is strictly below \(\bar P_c\).

\paragraph{Replacing unequal payments.}
For each original list write \(w=w_1\). If \(w\le\bar P_c\), keep just
the first position, so \(q_1=1\) and \(q_j=0\) for \(j>1\). Otherwise keep a random prefix of length \(K\)
with
\[
             \Pr(K\ge j)=\frac{(w_j-\bar P_c)_+}{w-\bar P_c}=q_j .
\]
Pay \(w\) throughout the prefix. Leave existing prefix types unchanged.

The first position makes the same contribution to surplus. At a later
position with \(q_j>0\),
\[
 (w_j-P)_+-q_j(w-P)_+\ge(1-q_j)(\bar P_c-P).
\]
Multiply by \(d_j(X)\) and integrate. By~\eqref{eq:exmoment} the
surplus falls strictly if \(0<w_j<w\) and \(j\le L_m\). This also
holds for a deleted positive payment at such a position, since
\(P(0)=0\) and \(d_j(X)>0\) for \(t<1\). There must be a positive-rate
list with such an unequal payment. Otherwise raising all positive
payments beyond \(L_m\) to the top payment and dropping zero positions
gives buyer weights with unchanged online value and at least the old
offline value, contradicting the buyer guarantee.

Offline keep every assignment surviving the prefix, averaging over
omitted names conditional on the retained names and the capacities.
This only decreases the loads in each realization. The reward lost
is at most \(\bar P_c\,s\) for lost expected mass \(s\), since
\(w_j\le q_j w+(1-q_j)\bar P_c\), with \(q_j=0\) for deleted positions.
Add one special type of rate \(s\) paying \(P(c)<W\) and assign it
fully offline. The resulting \(T\) has an allocation of reward
\(B_T\ge B^++s(P(c)-\bar P_c)\). The added online surplus is
\[
           s\int_0^1(P(c)-P(t))_+\,dt=cs(P(c)-\bar P_c).
\]
Mix the original rates and those of \(T\) in proportions \(1-\varepsilon,\varepsilon\)
and mix the two offline allocations in the same proportions. Then
\(\dot B=B_T-B^+\), whereas the strict decrease on the ordinary lists
gives \(\int_0^1\dot\Psi(X,P)<c(B_T-B^+)\), contradicting~\eqref{eq:extest}.

The second part of Lemma~\ref{lem:scalarbuy} transfers this guarantee to the actual market, so \(e_m^{\rm E}\ge c_m^+\). Together with Appendix~\ref{sec:small} and the buyer examples of Section~\ref{sec:sharp}, this proves~\eqref{eq:finiteorder} and Theorem~\ref{thm:exchange}.
\hfill\(\square\)

\section{Separation for nonexchangeable instances}\label{sec:two}

We prove Theorem~\ref{thm:two} by joining two copies of the tight
exchangeable example. Some buyers can take a single random job in
population 1 or fall back on any job in population 2. The construction
uses the gap
\[
                     b<\theta=.683<\gamma .
\]
The first inequality leaves room in the offline capacity constraint
that was tight at \(b\). The second makes the fallback more frequent
near the end of the online process than the demand we remove from
population 2. Indeed, the random job is then occupied with probability
close to \(x(0)=\gamma\) on the reference path.

\paragraph{The buyers.}
Use the distribution and payments of Section~\ref{sec:sharp} in each
population, including flexible and private buyers. Put
\[
 r=10^{-7},\qquad \rho_1=1-6r,\qquad \rho_2=6r,\qquad \ell=1-\eta^{73},
\]
where \(\rho_i\) is the share of jobs in population \(i\). Measure
rates per job of the whole market. Remove degree-73 buyers at rates
\(r\) and \(\theta r\) from populations 1 and 2, respectively, in
proportion to their rates across cutoffs. There are enough since
\(6\lambda^*_{73}>\theta\). Add the following buyers, all paying \(P(\gamma)\).
\begin{itemize}
\item At rate \(r\ell\), a buyer can take one uniform job in
population 1 or any job in population 2.
\item At rate \(\theta r\ell\), a buyer can take any job in population 1.
\end{itemize}

\paragraph{The offline allocation.}
We can serve all new buyers while keeping every remaining buyer's
target \(Q_k(v)\). First fill the ranks in \((0,1-\eta)\) in both
populations, using every buyer who can reach them. In one original
copy, a subset of length \(1-z\), \(\eta\le z<1\), has capacity
at most \(F(1-z)\). The rate reaching it minus this capacity bound is
\[
 R+\sum_k \lambda^*_k(1-z^k)-F(1-z)=H(z)\ge0,\qquad H=H_\mu .
\]
Equality at \(\eta\) gives the correct total mass. Each removed buyer
hit the interval with probability \(\ell\), so the total is unchanged.

Test a union of subsets in the two populations. If both have positive
length, every new buyer can use the union and the removed buyers
contributed at most their replacement mass. For population 2 alone,
\(r\ell>\theta r\). For population 1 alone the excess is at least
\[
            \rho_1 H(z)+r\big[z^{73}-\eta^{73}+\ell(\theta-z)\big].
\]
The bracket is positive at \(b\) since \(b<\theta\). It is nonnegative
outside \([\theta,.99]\) since \(.99^{73}-\eta^{73}>1-\theta\), and on this interval \(H(z)>r\)
(Appendix~\ref{app:sepcheck}), enough to cover the bracket's possible
deficit of at most \(.32\).

These are the max-flow conditions for filling the interval, on any
partition split at \(1-\eta\). For this flow we can pool all cutoffs
of the same degree in each population, since they have identical
choices. Split each routed amount back in proportion to the rates.
An ordinary buyer missing the interval
takes its smallest rank if that rank is below \(1-v\). At ranks
\(u>1-\eta\) the resulting density per job in either population is at
most \(\sum_k k(1-u)^{k-1}\mu_k\{v<1-u\}=-\log u\), by differentiating
\(H=0\). This gives the desired fractions. Denote the resulting
reward per job, including one unit from private buyers, by \(B_0\).

\enlargethispage{1.25\baselineskip}
\paragraph{Charging more for the fallback.}
Start with the online price \(P\) in both populations. At the common
free fraction \(X=1-x\), the two original copies gave equality
between the price bound~\eqref{eq:tangent} and \(\gamma\) times
their offline reward. We track the difference after changing the buyers.
As in Lemma~\ref{lem:transfer}, count a full-population option as
available even when the population is empty.

Raise the price in population 2 to \(P+d\), where
\[
 d(t)=\varepsilon t(L-t)_+,\qquad
 M=\int_0^L d(t)\,dt=\frac{\varepsilon L^3}{6},\qquad
 \|d'\|_2^2=2\varepsilon M .
\]
The decrease in the bound at \(X\) is proportional to \(rM\).
The algorithm can recover at most \(4r\|d'\|_2^2=8\varepsilon rM\)
by changing the two free fractions. Thus a small price increase
makes the recovery small relative to the decrease. We also need the
decrease to cover the fixed cost of replacing degree-73 buyers.
We use \(L=.02\) and \(\varepsilon=.0005\) to satisfy both requirements.

For \(0<t<L\) all ordinary payments exceed both prices. A buyer with
both options pays the higher price in the surplus bound precisely
when its choice in population 1 is occupied. At free fractions \(u_1,u_2\)
in populations 1 and 2 the price increase therefore changes the
integrand by
\[
 -\rho_2 d'u_2-d\left[
 \rho_2\left(R+\sum_k \lambda^*_kG_k(u_2)\right)
             -\theta rG_{73}(u_2)+r\ell(1-u_1)\right].
\]
At \(u_1=u_2=X\), integration by parts of the first term cancels the
original sales in population 2 by the equation for \(X'\).
The remaining decrease is
\[
 r\int_0^L d(t)\big[\ell x(t)-\theta G_{73}(X(t))\big]\,dt
                 >.006\,rM .
\]
Indeed \(x(t)\ge .701-1.1t\) by the total arrival rate excluding
private buyers, and the density \(d/M\) has mean \(L/2\).

\paragraph{Allowing both free fractions to change.}
At the original prices, replacing the buyers costs less than
\(.001\,rM\) in the difference between the price bound and the
offline target. For the new prices, the key to bounding recovery is
that the original integrand has zero slope at \(X\) and the buyers of
degrees 2, 3 and 4 impose a quadratic loss for moving away from \(X\).
Maximizing a linear term minus this loss gives the recovery bound
above. Appendix~\ref{app:sepcheck} verifies both estimates, allowing
the algorithm to choose \(u_1,u_2\) independently at every time. Thus the
online bound is at most \(\gamma B_0-\Delta\), where
\[
                 \Delta=(.006-.001-.004)rM=.001\,rM>0 .
\]

\paragraph{A finite instance.}
Take any multiple \(m\) of \(10^7\) with \(m\ge128/\Delta^2\)
and \(m_i=\rho_i m\). Sample ordinary lists with replacement.
Round ordinary payments down to a grid of width \(\delta=\Delta/16\)
and use private rate \(\sigma=\Delta/16\) per job. Lemma~\ref{lem:transfer}
preserves the online upper bound. The offline loss per job is at most
\[
 \delta+(1.31+.5)\sigma+
          1.31\sum_{i=1}^2\frac{\rho_i}{\sqrt{m_i}}
 \le \delta+1.81\sigma+1.31\sqrt{2/m}<\Delta .
\]
Thus \(V\le\gamma B_0-\Delta<\gamma B\). \hfill\(\square\)

\clearpage\appendix
\section{Turning rank allocations into finite instances}\label{app:limits}

Here we give the finite construction used in Sections~\ref{sec:sharp} and~\ref{sec:two}. Population \(i\) contains \(m_i\) jobs and has share \(\rho_i=m_i/m\). Each ordinary buyer draws a specified number of names independently and uniformly in each prescribed population, \emph{with replacement}. Merge repeated names. The buyer may also have access to a whole population. The payment is the same at all its neighbors, and at most \(W\).

For each population partition \((0,1)\) into \(m_i\) equal intervals, allowing further subdivision. A \emph{rank allocation} gives each sampled name an independent uniform rank in its population. It routes the supply of each tuple of intervals to intervals hit by the tuple or accessible by a whole-population option. The capacity of interval \(I\) is \(\rho_i\int_I-\log u\,du\) per job of the whole market.

\begin{lemma}[Finite construction]\label{lem:transfer}
Suppose a rank allocation earns \(B_0-1\) per job. Round ordinary payments down by at most \(\delta\) to a finite grid. Add at each job a private buyer stream of rate \(\sigma>0\) offering \(1/\sigma\) for that job alone. Then the offline value per job satisfies
\[
                 B\ge B_0-\delta-(W+1/2)\sigma
                            -W\sum_i\frac{\rho_i}{\sqrt{m_i}} .
\]
For nonnegative absolutely continuous prices \(P_i(t)\) with \(P_i(0)=0\), the online value per job satisfies
\[
 V\le\sum_i\rho_iP_i(1)+
 \int_0^1\sup_{0\le u_i\le1}\left\{
   \sum_i\rho_i(1-P_i'(t))u_i+\mathcal S(t,u)\right\}dt ,
\]
where \(\mathcal S\) is the rate of ordinary surplus. For each buyer take the maximum of zero and the payments net of prices on its free choices. Average over its draws and sum with the arrival rates. One may use the unrounded payments and always count a whole-population option as available.
\end{lemma}

\begin{proof}
First split the arrival streams by their sampled names and rounded payments. Only finitely many distinct offers remain. Summing the flows of coincident offers preserves feasibility, so the construction also works for a continuum of initial payments at finitely many degrees. The loss from rounding is at most \(\delta\), since the total capacity per job is one in the rank allocation.

In the transportation problem~\eqref{eq:transport}, sort the exponential capacities in each population in decreasing order. Assign the equal intervals to the jobs in this order. A uniform rank now selects a uniform job. Independent ranks therefore give exactly the supply of every ordered tuple of job names, conditionally on the capacities. Adding the flows of any subdivisions gives a proposed allocation to the jobs. The proposed load at a job in a population of size \(m_i\) is at most the average of \(-\log u\) over its interval.

Let \(\widehat Z\) be the step function of sorted capacities in that population. The mean amount per job we need to trim is at most
\[
 \E\int_0^1(-\log u-\widehat Z(u))_+\,du
   =\int_0^\infty \E(e^{-v}-\widehat S(v))_+\,dv
   \le \frac12\int_0^\infty\sqrt{\frac{e^{-v}}{m_i}}\,dv
   =\frac1{\sqrt {m_i}}.
\]
The first bound uses convexity on each interval. For the equality, at height \(v\) the two superlevel sets are initial intervals of lengths \(e^{-v}\) and \(\widehat S(v)\). The latter is a binomial count divided by \(m_i\), with mean \(e^{-v}\). The expected positive deviation is half the mean absolute deviation and hence at most half the standard deviation. Finally allocate \(\min(Z_i,\sigma)\) to the private stream at each job, displacing at most \(\sigma\) of ordinary flow. Its expected payment is \((1-e^{-\sigma})/\sigma\ge1-\sigma/2\). Apply~\eqref{eq:dfm}.

For the online bound, charge the job price at each assignment. If \(u_i(t)\) is the actual free fraction just before an arrival, the total charge per job is, by integration by parts along each sample path,
\[
           \sum_i\rho_i\left(P_i(1)-\int_0^1 P_i'(t)u_i(t)\,dt\right).
\]
The expected surplus per unit time from private streams is at most \(\sum_i\rho_i u_i\), conditional on the current state. Conditional on the free sets before the names are drawn, the availability indicators are functions of independent draws. Each has success probability \(u_i\) in its population. Merging duplicate names does not change whether any choice is free. Thus the conditional expected surplus rate is bounded by the stated expression. Maximizing over the fractions at each time proves the claim.
\end{proof}

\paragraph{The unweighted case.}
Take degrees \(2\le k\le K\) at rates \(1/[k(k-1)]\) as in Chierichetti et al.~\cite{CGPV}, with no private buyers. The full requests satisfy~\eqref{eq:cuts} since
\(\overline F(z)=\sum_{k\ge2}z^k/[k(k-1)]\).
By the first part of the proof the offline value is at least \(1-1/K-1/\sqrt m\). In elapsed time \(s=1-t\), the rate of new matches per job at occupied fraction \(y\) is at most \(1-\overline F(y)\). By convexity of \(\overline F\), the expected occupied fraction is bounded by the solution of \(z'=1-\overline F(z)\), \(z(0)=0\), namely \(1-\exp(1-e^s)\). Taking \(K,m\) arbitrarily large gives the upper bound in Table~\ref{tab:ratios}.

\section{Verifying the extremal distribution}\label{app:reference}

Two prices determine the distribution in Section~\ref{sec:sharp}.
The online price $P(t)$ measures the value of a free job. The offline
price $\varphi(z)$ measures the value of capacity at rank $1-z$.
Keep the reference path $x$ fixed. The contribution of one unit of
rate at $(k,v)$ to the right side of~\eqref{eq:phi}, integrated
against $\beta=P'$, is
\begin{equation}\label{eq:J}
 J_k(v)=\int_0^1\beta(t)[\gamma Q_k(v)-A_k(t)]_+\,dt
       =\int_0^{T_k(v)}P(t)(1-x(t)^k)\,dt .
\end{equation}
Here $T_k$ and $A_k$ refer to $x$. The equality follows by integration by parts. For a flexible buyer
the value is $P_0=\int_0^\gamma P(t)\,dt$.

\begin{proposition}[Prices for the reference distribution]\label{prop:prices}
There is a feasible distribution $\mu$ of the form in Section~\ref{sec:sharp}
and a trial ratio $\gamma\simeq .70131$ with $A_1(1)=\gamma$.
There is a nonincreasing price $\varphi$ with $\varphi(1-)=P_0$ such that
\begin{equation}\label{eq:pricegap}
 D_k(v)=\int_v^1 kz^{k-1}\varphi(z)\,dz-J_k(v)\ge0
 \qquad(k\ge1,\ 0\le v\le1).
\end{equation}
Equality holds on every interval used by $\mu$, and the price decreases
only where $H_\mu=0$.
\end{proposition}

\subsection{Equations for the reference distribution}\label{sec:referenceequations}

On the interior of an interval used by degree $k$, differentiation of
the desired equality gives $\varphi(v)=\gamma P(T_k(v))$. On
$(\eta,b),(b,z_D),(z_D,1)$ take $\varphi$ constant, with respective
values $\varphi_*,P_0+\xi,P_0$. Write $H=H_\mu$.
We seek ten parameters $r_1,r_2,r_3,a,\eta,b,z_D,\varphi_*,\xi,\gamma$.
Impose $D_k=0$ at the five right endpoints, $H=H'=0$ at
$b,z_D$, and $A_1(1)=\gamma$. We first explain how to obtain a
solution and verify feasibility. We then check~\eqref{eq:pricegap}
for every degree, including those absent from the distribution.

\paragraph{Rates and feasibility.}
Put $r_0=0,\ r_4=a$ and compute $\lambda^*_1,\ldots,\lambda^*_4$ in order
from~\eqref{eq:rate} at the right endpoints $r_i$. Each new cumulative
rate starts at zero by the preceding endpoint equation. If $Q(z)$
is the numerator in~\eqref{eq:rate}, positivity of the density amounts
to $zQ'(z)>(k-1)Q(z)$. This holds directly for degree one.
For degrees $2,3,4$ we check it on 256 equal parts of each interval.

For degree $h=73$ use the total rate $\lambda^*_h$ as a variable. Its
numerator satisfies $Q(a)=0$ and $.064<Q'<.066$ throughout
$[a,a+2\cdot10^{-22}]$. On this interval
$Q'(z)>h(h-1)\lambda^*_h z^{h-2}$, and the ratio
$h\lambda^*_h z^{h-1}/Q'(w)$ lies between $1.4\cdot10^{-22}$ and
$1.6\cdot10^{-22}$ for all $z,w$ there. Thus
$Q(\eta)=h\lambda^*_h\eta^{h-1}$ determines $\eta$ uniquely and continuously,
with $\eta-a$ between these bounds. This gives a positive density
through $\eta$ and $H''(\eta+)>0$.

By construction $H=0$ through $\eta$. For $z>\eta$ we have
\[
 H(z)=\overline F(z)-\overline F(\eta)-\sum_k \lambda^*_k(z^k-\eta^k).
\]
The nonzero coefficients of $(1-z)H''(z)$ have signs $+,-,-,+,-,+$
in degrees $0,1,2,3,71,72$. There are at most four positive roots
by Descartes' rule. At a solution the three double zeros of $H$
at $\eta,b,z_D$ already force four distinct roots of $H''$ by Rolle's
theorem. Thus there are no other zeros of $H$ above $\eta$, and
neither interior contact can have higher order. This proves $H\ge0$.
The reserve is $R=H(1)$.

\paragraph{Time and prices.}
Write $M_k(t)=\mu_k\{v:T_k(v)>t\}$ for the active rate and
$B_k(t)=\int [P(T_k(v))-P(t)]_+\,d\mu_k(v)$.
Starting at $x(0)=\gamma,\ P(0)=0$ with the five $B_k(0)$ unknown,
integrate
\[
 x'=-R\mathbf 1_{\{t<\gamma\}}-\sum_k M_k(1-x^k),\qquad
 P'=1+\sum_k kx^{k-1}B_k,\qquad
 B_k'=-P'M_k .
\]
All five rates are active at first. Drop the reserve at $\gamma$.
After a gap of duration $\delta b^h$, traverse the cutoff intervals
in order $h,4,3,2,1$, with a gap of duration $g_i$ immediately
before each interval $i\le4$. Rates stay constant in the gaps.
On interval $k$ the cutoff $v$ moves from right to left, with
\[
 \frac{dt}{dv}=-\frac{\gamma kv^{k-1}}{1-x(t)^k},
 \qquad M_k(t)=\mu_k([0,v]).
\]
Smaller degrees retain their full rates and larger ones have rate zero.

There are twenty unknowns, in the order
\[
 (r_1,r_2,r_3,a,b,z_D,\lambda^*_h,\varphi_*,\gamma,\xi/b^h,
 B_1(0),\ldots,B_4(0),B_h(0),\delta,g_1,\ldots,g_4).
\]
Impose the four contact equations at $b,z_D$, the five equations
$A_k(t)=\gamma Q_k(v)$ at the start of each cutoff interval
with $v$ its right endpoint, the five terminal values $B_k=0$,
terminal time one and the five price equations $D_k(v)=0$ at
those same endpoints.

The verification in Section~\ref{sec:refcheck} gives a solution with positive gaps and $|x|<.85$. Thus each
$A_k$ increases, and the change of variable preserves the deadline
equation throughout the corresponding interval. The singleton interval
ends at $v=0$, giving $A_1(1)=\gamma$. The right side
of~\eqref{eq:phi} has the prescribed derivative and initial value,
so $x=\Phi_\mu(x)$. In particular $0\le x\le\gamma$ and $x(1)=0$.
Since $B_k(t)=\int_t^1 P'(s)M_k(s)\,ds$, backward iteration for
$P'$ has a bounded nonnegative kernel. Its series converges by the
factorial bound for iterated integrals. Hence $P'\ge1$, the $B_k$
have the claimed integral form, and $P'$ is nonincreasing by the
equation for $P'$.

\subsection{Checking the price inequalities for all degrees}

We include the reduction to finitely many inequalities because the admissible degrees are unbounded. In this part $I_k=\int_0^\gamma x^k$. The consecutive deadline intervals and
$\gamma P(\gamma)>\varphi_*>P_0+\xi>P_0$ give a decreasing price $\varphi$, allowing constant intervals.

\paragraph{Reducing to the last endpoint.}
Where differentiable,
$D_i'(z)=iz^{i-1}[\gamma P(T_i(z))-\varphi(z)]$.
For $i<j$ the sign of $T_i(z)-T_j(z)$ is the sign of
\[
           \int_0^{T_j(z)}(x^i-x^j)\,dt-\gamma(z^i-z^j).
\]
This expression decreases strictly on $(0,1/2)$. The numerical tests for $i=2,3$ at $z=r_3$ and $i=4,5$ at $z=\eta$ give
$I_{i+1}>\gamma z^{i+1}$ and $I_i-I_{i+1}>\gamma z^i(1-z)$.
For $i=1$ at $r_3$ the first margin exceeds $.02$, while the second deficit is at most $.0004$. Since $A_2$ increases at speed at most one, $T_2(r_3)>\gamma+.01$. We have $.08<x(\gamma)<.1$ and $|x'|<2$, so the additional integral is at least $.01\cdot.06\cdot.9>.0004$. For larger $i$, the tests $I_4>\gamma\eta^4$, $I_5>\eta I_4$, and $I_6-I_7>\eta(I_5-I_6)$ suffice. Both sequences $I_i$ and $I_i-I_{i+1}$ are moments of positive measures, so their consecutive ratios are nondecreasing.

Thus $T_1>T_2>T_3>T_4$ through $r_3$, and $T_4>T_5>\cdots$ through $\eta$. Each $D_i$ vanishes on its own interval by its endpoint equation. For $i\le3$ it decreases before that interval and increases afterwards up to $r_3$. On $[r_3,a]$ the difference $T_i-T_4$ can change sign only from positive to negative, so a minimum is at an endpoint. $D_4$ increases from $a$ to $\eta$. For $5\le i<73$ the minimum up to $\eta$ is at $a$, and for $i\ge73$ it is at $\eta$. In comparing $a$ with $\eta$ the error is bounded by $2i\eta^{i-1}(\eta-a)$.

For $t_0=37\gamma/56$, the tests give $\gamma P(t_0)>\varphi_*$ and $T_i(b)>t_0$ for $i\le4$. For the other degrees use $1-b^5>37/56$. Hence $D_i$ increases on $(\eta,b)$. It is concave in $z^i$ on $[b,z_D]$. For $z\ge\gamma$, $A_i(t)\ge Q_i(z)t$, whence \eqref{eq:J} gives $J_i(z)\le Q_i(z)P_0$. Since $\varphi\ge P_0$, this proves $D_i(z)\ge0$ there. It remains to test the values at $\eta$.

\paragraph{The maximizing degree.}
Set $S_k=-D_k(\eta)$, $l=\gamma P(\gamma)-\varphi_*$, $u=\varphi_*-P_0-\xi$ and $\mathcal I_k=\int_0^\gamma(P(\gamma)-P(t))x(t)^k\,dt$. Expanding the price integrals gives
\[
 S_k=\mathcal I_k-l\eta^k-u b^k-\xi z_D^k+E_k .
\]
Here $E_k$ is the integral of $\beta(t)|\gamma Q_k(\eta)-A_k(t)|$ between $\gamma$ and $T_k(\eta)$. For $k=1,2,3,5,\ldots,11$ a triangle of height $|I_k-\gamma\eta^k|$ gives
\[
 E_k\le\frac{1.31(I_k-\gamma\eta^k)^2}{2(1-.351^k)} ,
\]
using $T_k(\eta)>t_0$, $x(t_0)<.351$, $\beta(t_0)<1.31$. The resulting $S_k/b^k$ are below $-10^{-5}$, with room for the error across $[a,\eta]$.

For $k\ge4$, $T_k(\eta)>\gamma$. Use
\[
 0\le E_k/b^k\le L_k=\frac{\beta(\gamma)I_k^2}{2(1-\gamma^k)b^k},
 \qquad N_k=\frac{z_D \mathcal I_k-\mathcal I_{k+1}}{b^k}.
\]
Both $L_k$ and $N_k$ are convex sequences. For the first, expand $1/(1-\gamma^k)$ as a geometric series and write $I_k^2$ as a double integral. For the second, the integrand is a nonnegative weight times $(x/b)^k$. Also $bL_{k+1}\le\gamma^2 L_k$, so $L_k$ decreases since $\gamma^2<b$. Subtracting $z_D S_k$ from $S_{k+1}$ cancels the term in $z_D^k$. Therefore
\[
 u(z_D-b)-N_k-z_D L_k
 \ \le\ \frac{S_{k+1}-z_D S_k}{b^k}
 \le\ u(z_D-b)+l(z_D-\eta)(\eta/b)^k-N_k+\gamma^2 L_k .
\]
The lower bound exceeds $3\cdot10^{-5}$ at both 12 and 72, hence between them by concavity. The upper bound is below $-5\cdot10^{-4}$ at 73 and decreases thereafter, since $N_{73}>N_{72}$. Thus $S_k/z_D^k$ increases strictly from 12 to 73 and decreases strictly thereafter. Its maximum is $S_{73}/z_D^{73}=0$. The margin for $12\le k\le72$ is at least $3\cdot10^{-5}b^{72}>2\cdot10^{-17}$, more than the error across the last interval. For $k\ge74$ we obtain $D_k(\eta)\ge3\cdot10^{-16}z_D^{k-74}$. This proves~\eqref{eq:pricegap}. The interval checks use only degrees $1$ through $13$ and $72,73,74$ in the moment calculation. \hfill$\square$

\subsection{Numerical verification of existence}\label{sec:refcheck}

\paragraph{The interval of degree 73.}
For $T=\gamma+\delta b^h$ we divide the two equations at $\eta$
by $b^h$. Integrating the three constant prices gives
\begin{align*}
 0&=\delta-\int_0^T(x(t)/b)^h\,dt+\gamma(\eta/b)^h,\\
 0&=\varphi_*-P_0-\varphi_*(\eta/b)^h+\frac{\xi}{b^h}(z_D^h-b^h)
       -b^{-h}\int_\gamma^T P(t)\,dt+\int_0^T P(t)(x(t)/b)^h\,dt .
\end{align*}
This avoids subtracting two nearly equal integrals of order one.

For the numerical integration first put all the rate $\lambda^*_h$ at $a$.
We bound the effect of restoring its interval separately. Since
\[
 \eta^h-a^h\le h(.465)^{h-1}(1.6\cdot10^{-22}),
\]
the two contact values and $R$ change by less than $10^{-40}$,
the slopes do not change, and $(\eta^h-a^h)/b^h<10^{-28}$.
At time $T$ the enclosures give $|x|<.1,\ |P|<1.1,\ |B_k|<1$.
While $|x|<.2,\ |P|,|B_k|<2$, the traversal takes at most
$\gamma(\eta^h-a^h)/(1-.2^h)<9\cdot10^{-43}$.
The total rate is below two and
$|P'|\le1+2\sum_{k\ge1} k(.2)^{k-1}<5$. Thus all time derivatives,
including those of the four low-degree moment and payment integrals,
are bounded by 100. The stated bounds cannot be exited, and a change of
$10^{-38}$ in each of these state variables covers the traversal.
The missing cutoff price integral relative to $\varphi_*$ is at most
$4i(\eta-a)$ for $i\le4$. Together the direct changes to each residual
are below $10^{-20}$, apart from the effects of the reserve and state
changes propagated by the differential equations.

\paragraph{Existence and numerical bounds.}
Let $f$ be the exact vector of twenty residuals and $\widetilde f$ the one
with the last interval replaced by its endpoint. Use a numerical zero $\zeta_0$ of $\widetilde f$ and an approximate inverse $\mathcal M$ of $\widetilde f'(\zeta_0)$. For reproducibility, Newton iteration can start at the following values in the order given above, reading across rows.
\[
\begin{array}{rrrrr}
 .18553&.23177&.30290&.46436&.68119\\
 .99999&.12656&.50618&.70131&.00566\\
 .25355&.14079&.30691&.29890&.12639\\
 .11841&.04827&.03718&.01965&.01191
\end{array}
\]
Neither $\zeta_0$ nor $\mathcal M$ needs an a priori accuracy guarantee.
On the box $\mathcal B$ of coordinate radii $s_i$ about $\zeta_0$,
we bound
\[
 \max_i\frac{|(\mathcal M\widetilde f(\zeta_0))_i|+
       \sum_j\sup_{\mathcal B}|(I-\mathcal M\widetilde f')_{ij}|\,s_j+
       \sup_{\mathcal B}|(\mathcal M(f-\widetilde f))_i|}{s_i}.
\]
For the last term we interpolate linearly from zero to any allowed
reserve and state changes, bound the derivative in this extra variable,
and include the direct residual bounds above. This avoids differentiating
the short interval with respect to the parameters.

With radii $10^{-10}$ except $10^{-14}$ for $z_D$ the bound is
below $.024$. Recenter by one approximate Newton step and repeat
with radii $2\cdot10^{-16}$ except $2\cdot10^{-20}$ for $z_D$.
The new box lies inside the first and the bound is below $.33$.
In particular $\mathcal M$ is invertible since $I-\mathcal M\widetilde f'$ has norm below one
in the weighted maximum norm. The continuous map $\zeta\mapsto\zeta-\mathcal M f(\zeta)$
takes the box into itself. Brouwer's theorem gives a zero of $f$.
Every such zero also belongs to the image of the box. We obtain
\[
  \gamma\simeq .70131,\qquad b\simeq .68119,\qquad z_D\simeq .99999 .
\]
These values and the rates in Section~\ref{sec:sharp} are rounded for display. We use the enclosures in all subsequent checks.
The initial and terminal values give $1\le\beta\le\beta(0)<2.4$
and $P(1)<1.31$.

\paragraph{Integration and error bounds.}
Normalize each smooth interval to unit length. At every step enclose
the solution in a box by verifying that the initial state plus the
field on the box times any partial step lies in its interior. A first
exit would violate this test. Use Taylor expansion at the left
endpoint, bounding the remainder over the whole box. Apply the same
procedure to the differentiated equations. For a clock inversion,
divide the time residual by a lower bound on the absolute clock
derivative over the step. The resulting enclosures on the grid used
in Appendix~\ref{app:global} have errors below $2\cdot10^{-13}$ for
$x,P,\beta$, the integrals of $x^k$ and those of $P\,dA_k$ for
$k\le12$. For numerical verification we used interval arithmetic,
with at most 88 steps per smooth interval and Taylor orders 11 through 18.
Logarithms can be enclosed by scaling by powers of two and using
$\log u=2\sum_{j\ge0}v^{2j+1}/(2j+1)$, $v=(u-1)/(u+1)$.
For $|v|\le.35$ the tail after degree 79 is below $10^{-37}$.

\section{The area comparison}\label{app:global}

We prove the area bound in Section~\ref{sec:sharp} and the stronger bound for finite markets together. The two extra inputs for a market of size \(m\) are a gain of order \(1/\sqrt m\) from a second offline cut and a loss of order \(1/m\) in the online hit probabilities. We prove these estimates separately in Appendix~\ref{app:finite}.

\subsection{The loss from changing the distribution}

Keep the path \(x\) and prices of Proposition~\ref{prop:prices}. All time integrals without limits are over \([0,1]\). Start with a feasible law \(\nu^0\) of finite support at the trial ratio \(\gamma\). The two choices of hit probabilities are
\[
\begin{array}{lll}
 \omega=0, &\widetilde G_k=G_k &\text{for independent draws},\\
 \omega=1/m, &\widetilde G_k=\widehat G_k &\text{for }m\ge1900,\ k\le m .
\end{array}
\]
Write \(Q=Q_k(v)\) and \(\widetilde A_k(t)=\int_0^t\widetilde G_k(1-y(s))\,ds\).

Move requests with \(v>\gamma\) to the reserve at their requested mass, and call the remaining law \(\nu\). This only relaxes the cuts. With independent draws, moving a request can only increase its contribution to~\eqref{eq:phi}, since \(A_k^y(t)\ge(1-\gamma^k)t\ge Qt\) for such a request. To cover both cases, use the larger of its new contribution and its original one with the prescribed hit probabilities. Thus we solve
\begin{equation}\label{eq:freturn}
 y=\Phi_\nu(y)+\mathcal E(y).
\end{equation}
Here \(\mathcal E(y)\) is the sum, weighted by original rates, of the increases needed to bring each contribution in \(\Phi_\nu(y)\) up to at least \([\gamma Q-\widetilde A_k]_+\). The original reserve is unchanged. For \(\omega=0\) the error is zero. In either case iteration as in Section~\ref{sec:sharp} gives a unique nonincreasing path in \([0,\gamma]\) dominating the path for the original requests.

The loss from changing the law while keeping the path fixed is
\begin{equation}\label{eq:gloss}
 L=L_\nu=-\int\beta(\Phi_\nu(x)-x)
 =\int_{(0,1)} H_\nu\,(-d\varphi)+\sum_k\int D_k(v)\,d\nu_k(v).
\end{equation}
Indeed, by~\eqref{eq:J} and~\eqref{eq:pricegap}, the ordinary requests
contribute $\int\varphi\,d(\overline F-H_\nu)-\sum_k\int D_k\,d\nu_k$
to $\int\beta\Phi_\nu(x)$. Integration by parts cancels the reserve
term $P_0H_\nu(1)$ since $\varphi(1-)=P_0$. Both terms on the right of
\eqref{eq:gloss} vanish for $\mu$ and are nonnegative for $\nu$.

\begin{proposition}[Area comparison]\label{prop:global}
If \(L>.01965\sqrt\omega\), then
\[
             \int y < 1-\gamma-.0002\sqrt\omega .
\]
\end{proposition}

For independent draws the hypothesis is automatic. Indeed, \(L=0\) would force \(H_\nu=0\) on the first cutoff interval since \(\varphi\) has strictly negative derivative there. On any open subinterval free of cutoffs the load is a polynomial and cannot equal \(\overline F\), whose second derivative is \(1/(1-z)\). For finite markets Lemma~\ref{lem:twocuts} supplies the stated lower bound on \(L\) for the requests of the offline optimum.

\paragraph{How much can a change in the path recover?}
Suppose the proposition fails. Set \(\delta=y-x\) and \(d=.0002\sqrt\omega\), so \(\int\delta\ge-d\). To account for the change in the path, linearize the active terms at $x$.
For any law $\nu$ put
\[
 (K_\nu h)(t)=\sum_k\int \mathbf{1}_{t<T_k(v)}
 \left(\int_0^t k x(s)^{k-1}h(s)\,ds\right)d\nu_k(v).
\]
Here $T_k$ is always computed at $x$. Interchanging the time integrals
shows that the price equation is $\beta=1+K_\mu^*\beta$. Write
\[
 f=\Phi_\nu(x)-x,\qquad g=K_\nu^*\beta-(\beta-1).
\]
Subtract \(x\) in~\eqref{eq:freturn}, multiply by \(\beta\) and integrate. Since
\(\int\beta\delta=\int\delta+\int\beta K_\mu\delta\), we obtain
\begin{equation}\label{eq:grecover}
 L+\int\delta=\int g\delta+
       \int\beta\big(\Phi_\nu(y)-\Phi_\nu(x)-K_\nu\delta\big)
       +\int\beta\,\mathcal E(y).
\end{equation}
It suffices to bound the right side plus \(d\) by less than \(L\). The functions \(f,g\) are linear in the change of law. We will bound both by multiples of \(\sqrt L\) and use the path equation to do the same for \(\delta\). The nonlinear term comes from the curvature of the powers and changes in the deadlines.

\subsection{A common bound for the two paths}

Write \(h_\pm=\max(\pm h,0)\). Round \(\gamma\) up to the next multiple \(\bar\gamma\) of \(5\cdot10^{-6}\) and put
\[
 \bar y(t)=\max\{.092,\min(\bar\gamma-.657t,\bar\gamma+.092-t)\}.
\]
On \([0,\gamma]\) every power \(u^k\) has first and second derivatives bounded by \(1.48\) and \(7.4\). The reference calculation gives \(x(\gamma)>.0887\), total rate below \(1.04\), \(1\le\beta<2.4\) nonincreasing, \(P(\gamma)>.998\) and \(P(1)<1.31\).

\begin{lemma}\label{lem:common}
Under the assumed failure of Proposition~\ref{prop:global}, \(L<.0048\). The rate of \(\nu\) including reserve is at most \(1.25\). Moreover
\[
 x,y\le \bar y,\qquad
 \int\delta_\pm<.001,\qquad
 \delta(t)<\begin{cases}.00055&t\le .45,\\ .0032&.45<t\le\gamma.\end{cases}
\]
For \(x,y\) the deadlines in the unmodified map \(\Phi_\nu\) are at least \(t_{\min(k,3)}\), where \((t_1,t_2,t_3)=(.44,.48,.53)\). We use deadline one if a target is never reached.
\end{lemma}

\begin{proof}
For \(t\le\gamma\), use
\[
 [\gamma Q_k(v)-A_k^y(t)]_+
 \le(\gamma-t)Q_k(v)+\int_0^t(y(s)^k-v^k)_+\,ds.
\]
Summing and applying the cuts gives
\[
 y(t)\le\gamma-t+\int_0^t\overline F(y(s))\,ds+\mathcal E(y)(t).
\]
The same bound holds for \(x\) without the error. Let \(z'=\overline F(z)-1\), \(z(0)=\gamma\). Then \(1-\log(1-z(t))=(1-\log(1-\gamma))e^{-t}\), giving \(z(\gamma)<.09082\).

Section~\ref{sec:finiteerror} proves the following estimates directly from the hit probabilities, using only the preceding cut inequality. They are immediate for \(\omega=0\) by comparison with \(z\).
\begin{equation}\label{eq:ferr}
\begin{gathered}
 x,y\le \bar y,\qquad x,y\le \bar z(t)=z(t)+.38\omega e^{1.22t}\quad(t\le\gamma),\\
 0\le\mathcal E(y)\le .38\omega,\quad
 \int\beta\,\mathcal E(y)\le .263\omega,\quad
 0\le A_k^y-\widetilde A_k\le .29\omega .
\end{gathered}
\end{equation}
All reference requests stay active up to \(\gamma\), so \(x'\le\overline F(x)-1\) there. Thus \(z-x\) is nondecreasing. At \(.45\) it is below \(.00007\) by the reference calculation. At \(\gamma\) it is below \(.09082-.0887\). Adding at most \(.90\omega\) gives the pointwise bounds on \(\delta\).

\paragraph{After time \(\gamma\).}
The excess area of \(\bar z\) over \(z\) through \(\gamma\) is below \(.423\omega\) for \(\omega>0\). To account for this and the change in hit probabilities, start the next comparison at \(t_0=\gamma+1.2\omega\). Put \(\bar I_k=\int_0^\gamma z^k\). Then
\[
 \widetilde A_k(t_0+s)\ge\gamma+s-\bar I_k-\int_0^s y(t_0+v)^k\,dv
            =\gamma(1-\mathcal B_k(s)),
\]
since \(1.2(1-.092)>1.48\cdot .423+.29\). The same holds for \(x\) with the original hit probabilities. From \(\gamma\) onwards the reserve contributes zero, so we can use the cuts for the original law \(\nu^0\). For any random variable \(D\in[0,1]\) satisfying \(\E D^k\ge \mathcal B_k(s)\) for all \(k\), convexity gives
\[
 y(t_0+s)\le\gamma\sum_k\int\E(D^k-v^k)_+\,d\nu_k^0(v)
                 \le\gamma\E\overline F(D).
\]
Section~\ref{sec:globalcheck} gives common choices for both paths. Using \(\bar z\) through \(\gamma\) and height \(.092\) from \(\gamma\) to \(t_0\), the common upper bound has area at most \(1-\gamma+\varepsilon\), where
\[
 \varepsilon=696\cdot10^{-6}+.54\omega .
\]
Thus \(\int\delta_+\le\varepsilon\) and both \(\int\delta_-\) and \(\int_0^\gamma(\bar z-y)\) are at most \(\varepsilon+d<.001\). Section~\ref{sec:globalcheck} uses the cut at \(.43\) to show that a rate above \(1.25\) would violate this bound.

For \(k\le3\) the deadline estimate follows from
\[
 \gamma(1-\gamma^k)-t_k+\int_0^{t_k}z(s)^k\,ds-1.48\cdot .001>0
\]
using four equal chords below the concave function \(z\). For higher degrees \(\gamma(1-\gamma^4)>.53\) suffices. Finally
\[
 L=-\int\beta\delta+\int\beta(\Phi_\nu(y)-\Phi_\nu(x))+\int\beta\mathcal E(y).
\]
Use \(-\int\beta\delta\le d+1.4\int\delta_-\) and the derivative bound on powers to get
\[
 L\le d+(1.4+1.25\cdot1.48\cdot1.31)\cdot .001+.263\omega<.0048 .\qedhere
\]
\end{proof}

\subsection{Bounding the two linear terms}

We use the cuts, $v\le\gamma$ and the rate
bound $\Lambda=1.25$. We divide time into
cells and seek bounds on each cell of the form
\[
 f_\pm\le F_\pm\sqrt L,\qquad g_\pm\le G_\pm\sqrt L.
\]
Write $w_k(z)=kz^{k-1}$. At a fixed time $t$ the contribution
of an offer $(k,v)$ to the two functions before subtracting the
reference is respectively
\[
 h_f(k,v)=[\gamma Q_k(v)-A_k^x(t)]_+,\quad
 h_g(k,v)=w_k(x(t))[P(T_k(v))-P(t)]_+ .
\]
The latter follows by interchanging the integrals in $K_\nu^*\beta$.
The corresponding reserve values are $(\gamma-t)_+$ and zero.

\paragraph{A linear program for $L\ge10^{-7}$.}
Choose either function $h$ and write $h_\infty$ for its reserve value.
Subtract $Q_k(v)h_\infty$ to obtain $\bar h$, whose aggregate over
the reference is $h_*=x(t)-(\gamma-t)_+$ for $f$ and $h_*=\beta(t)-1$ for $g$. The analogous net value
$J_k(v)-P_0Q_k(v)$ has aggregate $E=\int\beta x-P_0$ under the
reference and $E-L$ under $\nu$. For a signed number $\tau\ne0$, seek
a nonnegative nonincreasing step function $\pi$ and a nonnegative
error $\sigma$ satisfying
\begin{equation}\label{eq:dualcheck}
 J_k(v)-P_0 Q_k(v)+\tau\bar h(k,v)
 \le \int_v^1 w_k(z)\pi(z)\,dz+\sigma\qquad (0\le v\le\gamma).
\end{equation}
Integrate this inequality against $\nu$ and apply the cuts. The
resulting upper bound on $\operatorname{sgn}(\tau)f/\sqrt L$ or
$\operatorname{sgn}(\tau)g/\sqrt L$ is
\[
 \frac{L+\int_0^1\pi \overline F'-E-\tau h_*+1.51\sigma}{|\tau|\sqrt L}.
\]
The conservative coefficient $1.51$ exceeds $\Lambda$.
For fixed knots and $\tau$, the numerator and all the constraints
are linear in the price levels and $\sigma$. Any feasible solution
gives a bound. As a function of $L$, the quotient has its maximum at one of
the two endpoints of a positive loss interval. Section~\ref{sec:globalcheck}
gives the tests for all degrees, cutoffs and times.

\subsection{Small losses}\label{sec:smallloss}

The preceding linear program allows a fixed numerical error. As \(L\) tends to zero, we need a price that is exact on the support of \(\mu\). There are five degrees to fit. Two free price levels suffice for degrees 4 and 73. We account for the other three by moving the cuts at \(r_1,r_2,r_3\).

Throughout this subsection \(0<L\le10^{-7}\), \(\rho=\sqrt L\le.00032\) and \(\lambda_k=\|\nu_k\|\). Write \(\mathcal V_k=[r_{k-1},r_k]\) for \(k\le4\), with \(r_0=0,r_4=a\), and \(\mathcal V_{73}=[a,\eta]\). For all other degrees set \(\mathcal V_k=\{\eta\}\). Put \(P_k(v)=\gamma P(T_k(v))\).

\begin{lemma}[Moving three cuts]\label{lem:three}
Put \((\kappa_1,\kappa_2,\kappa_3)=(.029,.024,.0125)\). Then
\begin{equation}\label{eq:contactloss}
 \Delta_i=\overline F'(r_i)-\sum_{k\le i}w_k(r_i)\lambda_k,
 \qquad \sum_{i=1}^3\kappa_i\Delta_i^2\le 3L .
\end{equation}
\end{lemma}

\begin{proof}
Move the cut at \(r_i\) by \(s_i\), with \(|s_i|\le.004\), and let \(J_i\) be the interval traversed. If precisely the degrees \(k\le i\) contributed to the slope, the change in slack would be at most \(s_i\Delta_i+.75s_i^2\), since \(\overline F''<1.5\) there. The excess over this bound for a type \((k,v)\) is at most
\[
 R_{ik}(v)=\int_{J_i}w_k(z)
        \big[\operatorname{sgn}(s_i)(\mathbf1_{\{k\le i\}}-\mathbf1_{\{v<z\}})\big]_+\,dz .
\]
Thus a left move only counts \(k>i\) with \(v<r_i\), and a right move only \(k\le i\) with \(v>r_i\). The price drops at \(r_i\) by at least \(\kappa_i\), and
\begin{equation}\label{eq:threecharges}
             \sum_i\kappa_i R_{ik}(v)\le D_k(v).
\end{equation}
We verify these two facts just below. Multiply each new cut inequality by \(\kappa_i\) and sum. By~\eqref{eq:gloss},
\(\sum_i\kappa_i(-s_i\Delta_i-.75s_i^2)\le L\).
Maximizing each quadratic gives~\eqref{eq:contactloss}. Indeed an endpoint maximum would contribute at least \(.75\kappa_i(.004)^2>10^{-7}\).

To check the prices, recall \(D_k'=w_k(P_k-\varphi)\).
On \(\mathcal V_i\) for \(i\le3\), \(P_i-P_{i+1}\ge\kappa_i\), and this still holds through \(r_i+.004\). It suffices to check the right endpoint numerically. Indeed
\[
 -P_k'=\gamma^2w_k\,\frac{\beta(T_k)}{1-x(T_k)^k}.
\]
For \(v\le\eta\) all deadlines exceed \(.65\), where \(x<.15,\ \beta<1.10\). For \(k<j\le4\) on \(\mathcal V_j\), \(w_j/w_k\le.62\), so \(P_k-P_j\) decreases. The same calculation gives the adjacent gaps on \(\mathcal V_i\). This proves the price drops. For a nonzero charge from a left move, integrate from \(v\) up to \(r_{k-1}\) if \(k\le4\), and up to \(a\) otherwise. At this endpoint \(D_k\ge0\). Each charged segment in \(\mathcal V_i\) earns at least \(\kappa_i w_k\) by the ordering of deadlines in Appendix~\ref{app:reference}.

For \(v>r_k\), \(k\le3\), the first \(.004\) is covered by the same gap. The total possible charge is at most \(.004\sum_i\kappa_i<.0003\). On each later \(\mathcal V_j\), \(k<j\le4\), \(D_k\) is concave in \(v^k\) by the derivative formula. At the right endpoints we verify
\[
 D_k(r_j)>\max\{.0003,\ .0029(r_j^k-r_k^k)\}.
\]
Thus on \([r_k+.004,r_{k+1}]\) concavity preserves the first charge, and thereafter the bound covers all three. Across \([a,\eta]\) the change is below \(10^{-19}\), within the margins of these tests. Beyond \(\eta\) use the estimate below.
\end{proof}

\paragraph{The cost of a misplaced cutoff.}
The same calculation gives
\begin{equation}\label{eq:misplaced}
 D_k(v)\ge .0029\min_{z\in \mathcal V_k}|v^k-z^k|\quad(v\le\eta),
 \qquad D_k(v)-D_k(\eta)\ge .079(v^k-\eta^k)\quad(\eta\le v\le\gamma).
\end{equation}
For the second inequality use concavity in \(v^k\) on each constant-price interval. Check \(b,\gamma\) for \(k\le4\). For \(k\ge5\), \(T_k(\gamma)>.58\) and \(\gamma P(.58)>\varphi_*+.079\).

For the first inequality it remains to consider \([r_3,\eta]\) for \(k\ge4\). On \([a,\eta]\), \(P_4-P_{73}>.0087\). On \(\mathcal V_4\), \(P_4-P_k\ge P_4-P_7>.003\) for \(k\ge7\), checking the gap at \(a\) as above. For \(k=5,6\), \(D_k\) decreases on \(\mathcal V_4\) and \(D_k(\eta)>.003\eta^k\).

To cover the width of \([a,\eta]\) for degrees outside the support we record a bound also used below.
For \(5\le k\le72\) take \(\underline D_k\) equal to \(.9999\) times the lower bound on \(D_k(\eta)\) obtained from Appendix~\ref{app:reference} with
the triangle term bounded by \(1.056(\int_0^\gamma x^k-\gamma\eta^k)^2/[2(1-.1^k)]\). For \(k\ge74\) take \(\underline D_k=3\cdot10^{-16}z_D^{k-74}\).
For \(5\le k\le72\) we check \(2w_k(\eta)(\eta-a)<.0001\) times the original lower bound. Since \(|D_k'|\le w_k\), this gives \(D_k(a)>.0029\eta^k\) for \(k=5,6\). For \(k\ge74\) the minimum is at \(\eta\) and the width inequality follows by geometric decay. Thus for every degree outside the support
\[
 D_k(v)\ge \underline D_k>.0029(\eta^k-a^k),
\]
by the degree tests of Appendix~\ref{app:reference}. This proves~\eqref{eq:misplaced}.

\paragraph{Fitting the five degrees.}
Fix \(t\) and either function \(h\) of the preceding subsection. Write
\[
 \chi_k(v)=-\frac{\partial_v h(k,v)}{w_k(v)}
 =\gamma\mathbf1_{\{T_k(v)>t\}}
 \begin{cases}
 1 & (f),\\
 w_k(x(t))\beta(T_k(v))/(1-x(T_k(v))^k)& (g).
 \end{cases}
\]
On each reference interval use \(\chi=\chi_k\) for its degree \(k\), including 73 on \([a,\eta]\). On the three intervals after \(\eta\), separated by \(b,z_D\), use \(h_\infty+c_b,h_\infty+c_D,h_\infty\), respectively. Set
\[
 \mathcal R_k(v)=h(k,v)-\int_v^1 w_k(z)\chi(z)\,dz
                  -\sum_{k\le i\le3}p_i w_k(r_i).
\]
Choose \(c_b,c_D\) so \(\mathcal R_4(a)=\mathcal R_{73}(\eta)=0\), then solve \(\mathcal R_i(r_i)=0\) successively for \(p_3,p_2,p_1\). The first two equations are nonsingular since \(w_{73}/w_4\) increases strictly. As \(\mathcal R_k'=w_k(\chi-\chi_k)\), the residual vanishes on the support of \(\mu\).

The slack of \(\mu\) vanishes wherever \(\chi\) varies. Integration by parts as in~\eqref{eq:gloss} therefore gives \(f(t)\) or \(g(t)\) exactly as
\begin{equation}\label{eq:fit}
 \int H_\nu\,d\chi-\sum_{i=1}^3p_i\Delta_i+\sum_k\int \mathcal R_k\,d\nu_k.
\end{equation}
The middle term divided by \(\rho\) is at most
\(\sqrt{3\sum_i p_i^2/\kappa_i}\) in absolute value. We give bounds for the other terms in the same units.

\paragraph{Regular terms.}
Put
\[
 A_f=\max\{250\mathbf1_{\{t>.65\}},(2+|c_b|+|c_D|)/.079\},\qquad
 A_g=\max\{500,(3+|c_b|+|c_D|)/.079\}.
\]
Write \(A\) for the applicable bound. Except at \(z_D\) and a possible jump at \(T_i(v)=t\), we have \(|d\chi|\le A(-d\varphi)\). Indeed for \(g\) the continuous density ratio is at most
\[
 w_i(x(t))\left(\frac{|\beta'|}{\beta(1-x^i)}
             +\frac{w_i(x)|x'|}{(1-x^i)^2}\right)<30
\]
at the deadline, using \(|\beta'|<15,\ |x'|<1.04,\ x<.1\). Here differentiating the price equation bounds \(|\beta'|\) by
\(7.4(1.04)^2(1.31)+1.48(1.04)(2.4)<15\). For fixed jumps use the three price drops above and the drops at \(a,\eta,b\), at least \(.0087,.193,.108\).

Also
\[
 |\mathcal R_k(v)|\le A D_k(v)+\mathbf1_{\{k\ge5,\ k\ne73\}}|\mathcal R_k(\eta)|.
\]
To see this, integrate \(\mathcal R_k'\) from the reference interval for \(k\le4\) and from \(\eta\) otherwise. Up to \(\eta\) the differences of the \(\chi_i\) are bounded by \(\gamma\mathbf1_{\{t>.65\}}\) for \(f\) and \(.97\cdot1.48\) for \(g\). Now use~\eqref{eq:misplaced}. Beyond \(\eta\), use \(T_k(\gamma)>.443\), \(x(.443)<.35\), \(\beta(.443)<1.21\), giving \(\chi_k\le1.45\cdot1.48\) for \(g\). Thus~\eqref{eq:gloss} bounds the combined regular terms by \(A\rho\). The jump at \(z_D\) costs at most \(1.7\cdot10^7|c_D|\), since \(H_\nu(z_D)\le\min(1,L/\xi)\) and \(\xi>3.7\cdot10^{-15}\).

\paragraph{Residuals at \(\eta\).}
By~\eqref{eq:gloss} the total of \(D_k/\rho+.2\rho\) under \(\nu\) is at most \(1.25\rho\). Hence the normalized residual cost is bounded by
\[
 \max\left\{
 \max_{5\le k\le72}|\mathcal R_k(\eta)|\min\left(\frac{.0004}{\underline D_k},\frac{1.4}{\sqrt{\underline D_k}}\right),
 8.1\cdot10^7 Y\right\}.
\]
Indeed use \(1.25/(\underline D_k/\rho+.2\rho)\) and the arithmetic-geometric mean inequality. Here \(Y=|c_b|b^{74}+|c_D|\) plus \(\gamma^{74}\) for \(f\) or \(100x(t)^{73}\) for \(g\). For \(k\ge74\), \(Y\) bounds \(|\mathcal R_k(\eta)|/z_D^{(k-74)/2}\) since each term in this bound decreases with \(k\). Use \(|h_f(k,\eta)-Q_k(\eta)h_\infty|\le\gamma^k\) and \(P(1)<1.31\).

\paragraph{The moving jump.}
At most one cutoff $v$ in the interior of a reference interval satisfies
$T_i(v)=t$. The jump is downward, so only the negative estimate needs
its height times $H(v)$, where $H=H_\nu$.
On $[0,.69]$ we have $H''\le\overline F''<3.3$ distributionally.
For $v\le\eta$, $\overline F'(v)-1.25\le H'(v)\le\overline F'(v)$
where differentiable, since $w_k(v)\le1$.
Thus $v-H'(v)/3.3\in[0,.69]$. Evaluating the quadratic upper
bound there gives $(H')^2\le6.6 H$, so $\sqrt H$ is
$c_*=1.29$ Lipschitz through $\eta$.

On the five successive intervals $-d\varphi$ has density at least
$\sigma=.49,.18,.078,.054,3.6\cdot10^{-23}$, respectively.
Integrate $\sigma(\sqrt{H(v)}-c_*|z-v|)_+^2$ over the interval.
The omitted integral at either endpoint $u$ is at most
$\sigma H(u)^{3/2}/(3c_*)$, covered by the price drop times $H(u)$
since $H(0)=0$ and $H(u)\le10^{-7}/.0087$ at the other endpoints.
Hence
\[
 \rho^2\ge\frac{2\sigma H(v)^{3/2}}{3c_*},\qquad
 \frac{H(v)}{\rho}\le\left[\rho\left(\frac{3c_*}{2\sigma}\right)^2\right]^{1/3}.
\]
For degree 73 use $H(v)/\rho<3.4$ instead. Indeed for the nearer
endpoint $u$, either $H(v)\le4H(u)\le4\rho^2/.0087$
or $\sqrt{H(v)}\le c_*(\eta-a)$, in which case
$H(v)^2/\rho^2\le3c_*^2(\eta-a)/(2\sigma)<3.4^2$.

Multiply this bound by the jump height to obtain the last contribution to the negative estimate. Section~\ref{sec:globalcheck} specifies how we evaluate these bounds.

\subsection{Completing the area comparison}\label{sec:finitecalc}

We bound the right side of~\eqref{eq:grecover} plus \(d\), divided by \(L\). The same calculation works on each row of the table below. Its first five rows use the bounds on \(f,g\) just proved. In all rows put \(L_*=\min(L,.0008)\) and \(A=L/L_*\), so \(1\le A<6\). The law
\[
             (1-1/A)\mu+\nu/A
\]
is feasible with loss \(L_*\) and linear terms \(f/A,g/A\). Thus in every row we have cellwise bounds \(F_\pm,G_\pm\) on \(f_\pm,g_\pm\) divided by \(A\sqrt{L_*}\), with \(A=1\) in the first five rows. Use the preceding row's bounds at \(L_*=.0008\) in the last row.

\paragraph{The path difference.}
Write \(L_0\le L_*\le L_1\) for the endpoints of the row, using \(L_0=L_1=.0008\) in the last row. From the hypothesis on \(L\) and \(\omega\le1/1900\),
\[
 \frac{\omega}{L}\le b_*=
 \min\left\{\frac{L_1}{.01965^2},\frac1{1900L_0},\frac1{.01965\sqrt{1900}}\right\}.
\]
Omit terms with zero denominator. In the last row the minimum is \(1/(1900L_0)\). Increase \(F_+\) by \(.38 b_*\sqrt{L_1}\) to cover \(\mathcal E(y)/(A\sqrt{L_*})\). The first and half the second derivatives of the powers at either path are bounded by
\[
 \psi_1=\max(1,2\bar y,3\bar y^2),\qquad \psi_2=\max_{2\le k\le7}\binom{k}{2}\bar y^{k-2}.
\]
Use cells of length \(\Delta\), evaluating decreasing factors at left endpoints. Set \(\Lambda=1.25\). Since \(\delta=f+\Phi_\nu(y)-\Phi_\nu(x)+\mathcal E(y)\), monotonicity bounds the two signs separately. Upper bounds \(d_{\pm,j}\) for \(\delta_\pm/(A\sqrt{L_*})\) on cell \(j\) follow successively from
\[
 d_{\pm,j}=
 \frac{F_{\pm,j}+\Lambda\Delta\sum_{i<j}\psi_{1,i}d_{\pm,i}}
      {1-\Lambda\Delta\psi_{1,j}}.
\]
At each step we may reduce this bound using Lemma~\ref{lem:common}. Put \(M=.001/\sqrt{L_0}\), with \(M=\infty\) for \(L_0=0\). When \(L_0>0\), cap each sign at \(F_{\pm,j}+1.48\Lambda M\). On cells ending by \(.7013\) cap the positive sign also at \(.0032/\sqrt{L_0}\), or \(.00055/\sqrt{L_0}\) if they end by \(.45\).

\paragraph{Fixed deadlines.}
Set \(a=1\) in the first five rows and \(a=6\) in the last. Then \(v_\pm=\delta_\pm/\sqrt{L_*}\) satisfy \(v_\pm\le a d_\pm\) and \(\int v_\pm\le M\).
With the active terms fixed at their reference values, Taylor's theorem bounds the integrated quadratic error by
\(1.31\Lambda\int\psi_2(t)(1-t)\delta(t)^2\,dt\), since \(\int_t^1\beta\le1.31(1-t)\).
Including \(g\delta\) and dividing by \(L\) gives the bound
\[
 \int(C_+v_++C_-v_-),\qquad
 C_\pm=G_\pm+1.31\Lambda\psi_2(t)(1-t)d_\pm .
\]
For any \(p,q\ge0\), subtract \(p,q\) from the respective coefficients. Since only one sign is positive at a time, this gives the upper bound
\[
 (p+q)M+a\int\max\{0,(C_+-p)d_+,(C_--q)d_-\}.
\]
Omit the first term when \(p=q=0\).

\paragraph{Changing deadlines.}
At a reference deadline \(T\) of degree \(k\) the expression inside the positive part changes by \(\int_0^T(y^k-x^k)\). For \(j=\min(k,3)\), its magnitude divided by \(\sqrt{L_*}\) is at most
\[
 \Omega_j=\min\left\{j\bar\gamma^{j-1}M,\ a\max_\pm\int j\bar y^{j-1}d_\pm\right\},
\]
since \(k\bar y^{k-1}\le j\bar y^{j-1}\). Between the old and new deadlines the new expression decreases at speed at least \(1-\bar y(t_j)^j\). Its absolute integral there is bounded by the area of a triangle of height \(\Omega_j\sqrt{L_*}\) and base \(\Omega_j\sqrt{L_*}/(1-\bar y(t_j)^j)\). This holds also if the deadline is truncated at one. Since \(\beta(t_j)\le1+.31/t_j\) and \(L_*\le L\), the extra cost divided by \(L\) is at most
\[
       \Lambda\max_{1\le j\le3}\frac{(1+.31/t_j) \Omega_j^2}{2(1-\bar y(t_j)^j)} .
\]

Finally add \(.263 b_*+.011\) for \((\int\beta\mathcal E(y)+d)/L\).
We add \(.01\) to the four normalized input bounds before interpolation. Numerical verification with the rational recursions above gives the following upper bounds.
\[
\begin{array}{cccc}
 L &\text{time cells}&(p,q)&\text{total upper bound}\\ \hline
 (0,10^{-7}]                 &1000&(0,0)&.91\\
 {}[10^{-7},7\cdot10^{-6}]     &2000&(0,0)&.96\\
 {}[7\cdot10^{-6},4\cdot10^{-5}] &500&(0,0)&.833\\
 {}[4\cdot10^{-5},2\cdot10^{-4}] &250&(1,2)&.832\\
 {}[2\cdot10^{-4},8\cdot10^{-4}] &200&(1,3)&.950\\
 {}[8\cdot10^{-4},.0048]        &200&(2,12)&.920
\end{array}
\]
Every entry is below one, contradicting~\eqref{eq:grecover} since \(\int\delta\ge-d\). This proves Proposition~\ref{prop:global}. \hfill\(\square\)

\subsection{Numerical verification}\label{sec:globalcheck}

\paragraph{Area in Lemma~\ref{lem:common}.}
Put
\[
 \bar I_k=\int_0^\gamma z(t)^k\,dt
    =\int_{z(\gamma)}^\gamma \frac{u^k}{1-\overline F(u)}\,du .
\]
Up to $s=.002$, monotonicity gives $y(t_0+s)\le.092$.
Thereafter interpolate the laws in the table linearly. The moment of
each degree is affine between knots, so it suffices to check a linear
upper bound on $\mathcal B_k$ at both ends of each segment.
\[
\begin{array}{ccl}
s &\text{law of }D &\text{upper bound on }\gamma\E \overline F(D)\\ \hline
.002&.492\delta_{.243}+.508\delta_{.584}&.08921\\
.036&\delta_{.3924}&.06289\\
.074&\delta_{.318}&.03997
\end{array}
\]
Indeed $\gamma \mathcal B_k\le \bar I_k-s(1-.092^k)$, which is negative for $k\ge11$
at these knots by the test at 11 and monotonicity. Check the first ten
degrees by substitution. Let $W(s)$ integrate the upper bound through $s$, using $.092$ before $.002$ and linear interpolation afterwards. For degree one on the last segment use $\bar I_1-s+W(.036)+.06289(s-.036)$ from the preceding area bound. Thus, at $.074$,
\[
  \gamma \mathcal B_k\le \bar I_k-.074+.092^{k-1}W(.074)\le\gamma(.3172)^k.
\]

Thereafter let $u$ decrease from $.3172$ by $\gamma u'=\gamma \overline F(u)-1$
until zero. For $k\ge2$,
$\gamma(u^k-\mathcal B_k)'\ge1-.092^k-ku^{k-1}>0$.
Taking $D=\max(u,\mathcal B_1)$ thus gives
$\gamma \mathcal B_1'\le\gamma \overline F(\max(u,\mathcal B_1))-1$ and hence $\mathcal B_1\le u$.
Once $u$ reaches zero, the bound is zero. The same estimates apply to $x$. The area before adding the excess of $\bar z$ over $z$ and the delay is at most
\[
 \bar I_1+W(.074)+\int_0^{.3172}\frac{\gamma^2\overline F(v)}{1-\gamma \overline F(v)}\,dv
 <1-\gamma+696\cdot10^{-6}.
\]
Adding $(.423+1.2\cdot .092)\omega<.54\omega$ for $\omega>0$ proves the area estimate. For these integrals use 8192 equal trapezoids. The integrands are convex by their power series with nonnegative coefficients.

\paragraph{Rate.}
Since $\overline F'<1.22$ up to $\gamma+.90\omega$, we have
$\bar z(t)\ge\gamma-t+\int_0^t\overline F(\bar z(s))\,ds+.38\omega$ for $t\le\gamma$.
The last term covers $\mathcal E(y)$.
The total rate including reserve is $1+\theta$, where
$\theta=\sum_k\int v^k\,d\nu_k(v)$. At fixed $t\le\gamma$ let $\mathcal A$
be the set of terms still positive at $t$, and $\theta_{\mathcal A}$ their part
of $\theta$. Since $1-v^k\ge.425v^k$, subtraction gives
\[
 \bar z(t)-y(t)\ge .425(\gamma-t)(\theta-\theta_{\mathcal A})+
 \int_0^t\left[\overline F(\bar z(s))-\sum_k\int_{\mathcal A} (\bar z(s)^k-v^k)\,d\nu_k(v)\right]ds .
\]
The cuts make the integrand nonnegative. Once $\bar z$ reaches $c_0=.43$ at time
$t_*<.347$, put $w=c_0-\bar z$. Using $\bar z^k\le(\bar z/c_0)c_0^k$ and the cut at $c_0$,
the integrand is at least $(\theta_{\mathcal A}-.1322)w/c_0+.70w^2$. Here
$c_0\overline F'(c_0)-\overline F(c_0)<.1322$ and the quadratic coefficient follows from
$(c_0\overline F'(c_0)-\overline F(c_0))/c_0^2>.70$ and increasing $\overline F''$.
Since $w'>.889$, the quantity $q=\int_{t_*}^s w/c_0$ satisfies
$q\ge1.03(s-t_*)^2$ and $w^2\ge1.778c_0 q$. Retain the integral only
until $q=\tau_*(t)=\min(1.03(t-.347)^2,.425(.701-t))$ for
$.347\le t\le.701$. Substituting $q$ yields
\[
 \bar z(t)-y(t)\ge(\theta-.1322)\tau_*(t)+.175\tau_*(t)^{3/2}.
\]
At $\theta=.25$ the integral exceeds $.00110$, by integrating the two pieces separately. This contradicts the deficit bound $.001$ in Lemma~\ref{lem:common} and proves the rate estimate.

\paragraph{Computing the bounds in~\eqref{eq:dualcheck}.}
At each time node and for each sign of $\tau$ minimize the maximum
of zero and the two endpoint bounds derived from~\eqref{eq:dualcheck}
using the following finite tests.
Use $10^{-5}\le|\tau|\le .085$ for $f$, with upper bound $.029$ for $g$.
Round $b$ to the nearest multiple $b_0$ of $10^{-12}$.
For the four successive loss intervals from $10^{-7}$ to $.0008$,
divide $[0,b_0]$ into $4096,512,512,256$ equal parts, respectively.
Add one interval ending at $\bar\gamma$. Use a nonnegative nonincreasing
step price $\pi\le1.3$, zero beyond $\bar\gamma$ and at least
$\pi_0\in[0,.22]$ through $b_0$.

\emph{Degrees through 12.}
Check~\eqref{eq:dualcheck} at the knots, adding the larger of the two
adjacent chord errors to each left side. Indeed on a cell in $Q=1-v^k$
the price integral is affine and $J_k$ is convex. Write the positive
part in $h$ as $a[u]_+$, with $a=1$ or $w_k(x(t))$. For $\tau<0$
only a zero crossing of $u$ costs anything, since $u$ is concave.
For endpoint values $-d,e$ of opposite signs the error is at most
$|\tau|a\,de/(d+e)$ by comparison with the chord of $u$.
For $\tau>0$ only $g$ needs an allowance. Its $u=P(T_k)-P(t)$ has
decreasing derivative $\gamma\beta(T_k)/(1-x(T_k)^k)$.
By the endpoint tangents, use $\tau a$ times a quarter of the cell
length in $Q$ times the drop in this derivative.

\emph{Higher degrees.}
For $13\le k\le64$ impose only
\[
 J_k(0)-P_0+\tau\bar h(k,0)\le\pi_0 b_0^k+\sigma .
\]
Indeed for every $k\ge13$, $T_k\ge\gamma(1-\gamma^{13})$,
so the derivative of $J_k-P_0Q$ in $Q$ is at least
$\gamma(.998-2.4\gamma^{14})-.398>.289$. The perturbation costs at
most $.085\gamma$ or $.029\cdot.19\cdot2.4\gamma/(1-\gamma^{13})$,
so the derivative still exceeds $\pi_0$. Thus the test at zero
suffices with the price integral replaced by $\pi_0(b_0^k-v^k)_+$.
For $k\ge65$ impose $\sigma\ge6\cdot10^{-10}$. Indeed
$|\bar h_f(k,v)|\le\gamma^k$ by the Lipschitz bound on the positive
part, since $|\int_0^t x^k-t v^k|\le\gamma^k$.
Integrating against $\beta$ gives $J_k(v)-P_0Q\le1.31\gamma^k$,
and $h_g(k,v)\le1.31k\gamma^{k-1}$.

This is a linear program even with $|\tau|$ variable. Divide all
constraints and the objective numerator by $|\tau|$, using
$1/|\tau|,\pi/|\tau|,\pi_0/|\tau|,\sigma/|\tau|$ as variables.
At knots $v_i$ one can keep the constraints sparse by writing
$R_{k,i}=\int_{v_i}^1 w_k\pi$ and using
$R_{k,i}-R_{k,i+1}=\pi_i(v_{i+1}^k-v_i^k)$ with last value zero.
Only feasible upper bounds are needed. For example, after choosing
$\tau,\pi_0$ and the levels, increase $\sigma$ to cover the largest
deficit, evaluating the coefficients by the enclosures of
Appendix~\ref{app:reference}. No optimality check is required.

For numerical verification use the grid of spacing $5\cdot10^{-6}$
from Appendix~\ref{app:reference}. Interpolate $J_k$ and $P(T_k)$
to first order in $A_k$ using the preceding node. Their slopes
$P$ and $\beta/(1-x^k)$ are $2.4$- and $100$-Lipschitz in time.
Enclose the latter slope by the two exterior nodes in the chord test.
For $13\le k\le64$ integrate $x^k$ and $P(1-x^k)$ by trapezoids.
The variation of each integrand's derivative is below four by the
product rule, $\mathrm{Var}(x')\le2.08$ and $w_k(x)\le.19$.
Hence each quadrature error is at most half the squared mesh.
Adding $10^{-8}+10^{-6}|\tau|$ to the numerator covers these
interpolation and quadrature errors and rounding.

\paragraph{Between grid points.}
For $(V,V^*)=(\Phi_\nu(x),x)$ and $(K_\nu^*\beta,\beta-1)$ add
$Mt^2/2$ to both members, with $M=2$ and $22$, respectively.
Both become convex. Indeed $x''\ge-1.48(1.04)^2>-1.61$
distributionally, with positive derivative jumps at switches.
Here $\Lambda=1.25$. The first pair uses $1.48\Lambda(1.04)<2$. In $h_g$ both factors
decrease and the second is convex, giving
$7.4(1.61)\Lambda(1.31)<22$. Bound either difference using the
chord of one function and a neighboring secant extended under
the other. Write $V_i,V_i^*$ for the values after adding the quadratic. Let $a_i,b_i$ bound the two signs of
$(V_i-V^*_i)/\sqrt L$ at a node. On the first half of a cell set
$u=1/2$ and put $\sigma_j=V^*_{i+1}-V^*_i-(V^*_i-V^*_{i-j})/j$. The bounds are
\[
 \max(a_i,a_{i+1})+u \sigma_1/\sqrt{L_0},\qquad
 b_i+u\left((b_i+a_{i-j})/j+\sigma_j/\sqrt{L_0}\right),
\]
where $L_0$ is the lower loss endpoint. Take the minimum over available $1\le j\le9$ for the second bound. Reverse directions on the
other half and take the larger bound. For a boundary cell use $u=1$ from the available side. Add $4\cdot10^{-10}$ to the $\sigma_j$ for ordinate errors.

\paragraph{Small losses.}
Apply the bounds of Section~\ref{sec:smallloss} with \(\rho\le.00032\).
Enclose the expressions on each step of the Taylor integration,
retaining the largest upper bound for each time cell it meets.
Use interval sums to integrate the \(\chi_i\) over the active parts
of the reference intervals. For \(i<j\le4\), a fully active interval of
degree \(j\) contributes \(\gamma(r_j^i-r_{j-1}^i)\) to the integral
of \(w_i\chi\) for \(f\), including during gaps between successive deadlines.
For \(5\le k\le74\), put \(q_k=\int_0^\gamma x^k-\gamma\eta^k\).
Numerical verification gives
\[
 0<q_k\le T_k(\eta)-\gamma\le q_k/(1-.1^k)<.012 .
\]
Use \(1.045<\beta<1.055\) there. The interval \([a,\eta]\)
contributes less than \(2\cdot10^{-20}\) to the first four price integrals.
Round the bounds up and multiply by \(1.005\).

\section{The second position in a list}\label{app:moment}

We prove~\eqref{eq:exmoment} at the minimum of \(V-cB^+\)
in Section~\ref{sec:exchange}. A cut first bounds the free fraction
from below. We then apply the same sales inequality to the surplus
at the opening price to bound the slope of \(P\).

\paragraph{The cut.}
Write \(R_z^0\) for \(R_z\) with \(G_k\) in place of
\(\widehat G_k\) and availability one for special buyers.
Offline, ranks above \(u\) have expected capacity \(1-F(u)\).
Other ordinary assignments require a hit among ranks at most \(u\).
The ranks of distinct jobs are independent uniforms, so the mass
of assignments above \(z\) is at most
\[
 b_z=\min\{1,\inf_{0<u\le1}(1-F(u)+R_z^0(u))\}.
\]
At \(z=P(t)\) all online sales earlier in chronological time are
above \(z\). In the remaining time every offer above \(z\) is taken.
Thus~\eqref{eq:thresholdcount} gives
\begin{equation}\label{eq:excut}
 1-X(t)+\int_0^t R_z(X(v))\,dv\le c b_z .
\end{equation}

\begin{lemma}[Availability and the price slope]\label{lem:priceslope}
At the minimum,
\(c(1-.002)\le\int_0^1 X\le c\), and \(.98\le P'\le3.36\)
almost everywhere.
\end{lemma}

\begin{proof}
Recall that \(.63<c<.7014\).
If \(\int_0^t X=c\) for \(t<1\), use
\(R_z(u)\ge u R_z^0(1)\) and \(b_z\le R_z^0(1)\) in~\eqref{eq:excut}
to obtain \(X(t)\ge1\), impossible. Thus \(\int_0^1X\le c\).

Set \(\widehat X(s)=X(cs)\) on \([0,1/c]\), and
\[
 \underline d(u)=u(1-u)-(1-u)^2/1899,\qquad C=.7014.
\]
The lower envelope \(\underline X\le\widehat X\) constructed below from
\eqref{eq:excut} on \([0,T)\), \(T\le1/C\), satisfies
\begin{equation}\label{eq:availablechecks}
 \underline X(1/2)>.57,\quad \underline X(T-)>1-10^{-5},\qquad
 0\le\Delta=1-\int_0^T \underline X<
 \min\left\{.002,\int_{1/2}^T(.65-\underline X)_+\right\}.
\end{equation}
This proves the remaining area bound. Also \(\int_0^T(\widehat X-\underline X)\le
\Delta\), so \(\widehat X(1/2)<.65\) by monotonicity. Hence
\(\underline d(\widehat X)>.2\) through \(1/2\).

Integrate~\eqref{eq:thresholdcount} over \(z\ge P(1)\). Online
we take every offer above this level. Offline each buyer pays
at most its highest payment. Thus
\[
 \int_0^1\Psi(X(t),P(1))\,dt\le c\Psi(1,P(1))=c .
\]
By definition \(\Psi(u,P(1))\) is a nonnegative combination of
the prefix hit probabilities and the constant one, with coefficients
summing to one. Write \(1-f\) for the coefficient of \(\widehat G_1(u)=u\).
All other terms are at least \(\widehat G_2(u)\ge u+\underline d(u)\). Hence
\[
 c\ge\int_0^1[X+f \underline d(X)]\,dt\ge c(1-.002+.1f).
\]
Thus \(f<.02\), giving
\(P'=\Psi_u(X,P)\ge\Psi_u(1,P(1))\ge1-f>.98\).

For the upper bound, \(u\widehat G_k'(u)\le\widehat G_k(u)\).
For \(1\le k\le L_m\) this amounts to
\[
 \frac{m^k}{(m)_k}(1-u)^{k-1}(1+(k-1)u)\le1 .
\]
The left side starts at one, and successive ratios are at most
\((1-u_0^2)/(1-L_m/m)<1\). The derivative inequality also holds
for special buyers. Thus \(P'\le1/X\le3.36\).
\end{proof}

\begin{lemma}[Price at the second position]\label{lem:secondprice}
For \(\bar P_c=c^{-1}\int_0^c P\), we have
\(\int_0^1(\bar P_c-P)\underline d(X)>0\). The same holds for \(d_j(X)\)
in place of \(\underline d(X)\) whenever \(2\le j\le L_m\).
\end{lemma}

\begin{proof}
Put \(\widehat P(s)=P(cs)/c\), \(\int_0^1\widehat P=\bar P_c/c\), and
\[
 K(s)=\int_0^s \underline d(\underline X)-\min(s,1)\int_0^T \underline d(\underline X),\qquad
 J(v)=\int_0^v K(s)\,ds.
\]
Integration by parts gives
\[
 \int_0^T(\bar P_c/c-\widehat P)\underline d(\underline X)
 =\int_0^T\widehat P' K
 \ge .98J(T)+2.38\min_{[0,T]} J.
\]
Indeed the superlevel sets of \(\widehat P'-.98\) are initial
intervals by concavity, and this function lies in \([0,2.38]\).

Replacing \(\underline X\) by \(\widehat X\) after \(1/2\) can only increase
the integral since \(\widehat P(1/2)\ge\bar P_c/c\) and \(\underline d\)
decreases above \(.57\). Before \(1/2\), \(|\underline d'|\le.406\) on
\([.298,.65]\) and \(|\bar P_c/c-\widehat P|\le1.68\).
On \([T,1/c]\), \(\underline d(\widehat X)\le1-\underline X(T-)\).
Using~\eqref{eq:availablechecks} and the two bounds on \(J\) below,
\[
 \frac1{c^2}\int_0^1(\bar P_c-P)\underline d(X)
 >.98(.0029)-2.38(.0001)-.406(1.68)(.002)
       -\frac{3.36(10^{-5})}{.63^2}>.001 .
\]

For \(u<1\), the ratio \(d_2(u)/\underline d(u)\) is nondecreasing in \(v=1-u\).
For \(2\le j\le L_m\), \(d_j(u)/d_2(u)\) is proportional to
\[
 v^{j-2}\frac{1-(j-1)/m-v}{1-1/m-v}.
\]
This too is nondecreasing, since
\(m(1-(j-1)/m-v)(1-1/m-v)\ge v\). Thus \(d_j(X)/\underline d(X)\) is
nonincreasing in time and positive for \(t<1\). Bound it below
before the sign change of \(\bar P_c-P\) and above afterwards by
its value at that change.
\end{proof}

\paragraph{Numerical verification of the lower envelope.}
We need only one estimate comparing the two hit probabilities,
\[
 \widehat G_k(u)\ge \rho G_k(u),\qquad \rho=.9989,\qquad u\ge .298 .
\]
For \(k\le32\) the ratio is smallest at \(m=1900,\ u=.298\).
Substitution gives the bound for these degrees, and even
\(\widehat G_{32}(.298)>\rho\). Monotonicity in \(k\) covers the rest.
Thus \(R_z\ge\rho R_z^0\), including special buyers.

Hold \(z=P(cs)\) fixed. For \(s\le1\), substitute
\(R_z^0\ge F-(1-b_z)\) in~\eqref{eq:excut} and use
\(b_z+\rho s(1-b_z)\le1\). This gives
\[
 \widehat X(s)\ge1-C+C\rho\int_0^s F(\widehat X).
\]
For \(s>1\), choose \(u>0\) such that
\[
 \rho\int_0^s G_k(\widehat X)\ge G_k(u)
 \quad\text{for every }k,\qquad \rho s\ge1 .
\]
Summing yields \(\int_0^s R_z(\widehat X)\ge R_z^0(u)\).
The cut at \(u\) now gives \(\widehat X(s)\ge1-C+CF(u)\).
For \(s\ge1.0012\) it suffices to test \(k<32\), since
\(\rho s(1-.702^{32})\ge1\).

Take \(N=10000,\ M=10^{12},\ T=\lfloor N/C\rfloor/N\).
At successive left endpoints \(i/N<T\), use the two bounds with
left sums over preceding cells to define \(\underline X\). Keep \(\underline X(1)\)
until \(1.0012\), then take the largest admissible multiple of
\(1/M\) for \(u\), retaining the preceding bound if larger.
This gives~\eqref{eq:availablechecks}, \(J(T)>.0029\) and
\(\min_i J(i/N)>-5\cdot10^{-5}\). The trapezoidal rule for \(K\)
is exact and \(|K|\le1/2\), so \(\min J>-.0001\).

Round each increment and each new bound down to a multiple of \(1/M\).
For \(\log(1/u)\) sum \(2((1-u)/(1+u))^j/j\) over odd \(j\le25\),
rounding each term down. In left sums round powers of \(1-\underline X\)
up after each multiplication and test \(G_k(u)\) exactly.

\section{The lower bound for every market size}\label{app:finite}

Up to 1900 jobs one policy works for all payment thresholds. For larger markets we prove Lemma~\ref{lem:scalarbuy} by implementing deterministic sale rates and applying the area comparison in Appendix~\ref{app:global}.

\subsection{Up to 1900 jobs}\label{sec:small}

We prove \(V\ge cB\) for \(c=.70132\) and \(m\le1900\), even with edge weights.
We modify the availability probability in Section~\ref{sec:algorithm}.
The change increases the removal rate at time \(s<c/2\) and decreases
it at time \(c-s\). We compare the two times together, using the
fluctuations of the offline capacities.

\paragraph{One policy for all payment thresholds.}
With \(j\) available jobs, order buyer types by their best available
payment. Accept positive offers in this order up to total rate
\(jh(t)\), thinning uniformly at the last payment level. Assign each
accepted buyer uniformly among its best available jobs. By exchangeability
all available jobs receive the same rate. Set jobs aside as in
Section~\ref{sec:algorithm} to reach removal rate \(h=S'/S\) per job.

Fix a payment threshold. Let \(R_j\) be the total rate of buyers offering
more than this threshold on at least one of \(j\) given jobs. It is
increasing and concave in \(j\), being a nonnegative combination of
\(1-\binom{m-j}{k}/\binom{m}{k}\). Our sale rate above the threshold is
\(\min(R_j,jh)\). Offline, the number of such sales is at most the
maximum matching size using only edges above the threshold. By
\eqref{eq:dfm} this maximum has expectation \(\E\sum_i f_i(Z)\),
where \(f_i\) is the total flow to job \(i\) in the unweighted optimum
on these edges, with ties broken as in Section~\ref{sec:algorithm}.
It suffices to obtain a factor \(c\) at each threshold and integrate.

\paragraph{Availability.}
Use \(I_q,\mathcal D_t,\widetilde Z_i\) from Section~\ref{sec:algorithm}, replacing
\(\alpha\) by \(c\), with \(\mathcal D_t=\{i:e^{-Z_i}\le S(t)\}\). Set
\(d=.0181\) and solve
\[
 S(t)=1-c+\int_0^1\min(c,I_q(t))\,dq
             +d\int_0^{(\min(t,c-t))_+}\sqrt{S(u)}\,du.
\]
For \(t<c/2\), \(S'=S(1-\log S)+d\sqrt S\). Since
\(d/\sqrt{1-c}<.034\), comparison gives
\(1-c\le S\le\exp(1.034-[1.034-\log(1-c)]e^{-c/2})<.582\).
For \(c/2<t<c\), \(S'=S(1-\log S)-d\sqrt{S(c-t)}\) lies in
\((0,1)\), so \(S(c)<1\). Thereafter existence and monotonicity
follow as in Section~\ref{sec:algorithm}.

Numerical verification gives \(\int_0^1 S>c+5\cdot10^{-6}\).
For a lower bound use \(200000\) equal intervals in both variables,
left endpoints in time and right endpoints in \(q\), rounding each
new stock down to a multiple of \(10^{-12}\). These are lower sums
by monotonicity of \(S\) and of the formula in its inputs.
Thus \(S(1)=1\), and the argument of Section~\ref{sec:algorithm}
gives
\[
 \int_0^1\E\sum_i f_i(\widetilde Z_i(t),Z_{-i})\,dt=c\,\E\sum_i f_i(Z).
\]
For \(t>c\) the same conditional mean argument bounds the integrand
by the expected sale rate. For \(t<c\) we have \(\widetilde Z_i=Z_i\) on \(\mathcal D_t\)
and zero elsewhere.

\paragraph{Pairing times.}
Fix \(s<c/2\), \(t=c-s\), and put \(S_s=S(s), S_t=S(t)\),
\(J=|\mathcal D_s|, K=|\mathcal D_t|\), \(\tau=d/\sqrt{S_s}\). Then
\[
 h(s)=1-\log S_s+\tau,\qquad h(t)=1-\log S_t-\tau S_s/S_t .
\]
Let \(\chi_s=\ind_{\{R_J<Jh(s)\}}\) and define \(\chi_t\) analogously
using \(K\). Both indicators increase with their counts.
Order the capacities as \(\zeta_1\ge\cdots\ge\zeta_m\) and put
\[
 M_j=\sum_{i\le j}\zeta_i-R_j,\qquad U_v=\sum_{i\in \mathcal D_v}(Z_i-f_i(Z)).
\]
Since at most \(R_j\) can reach the first \(j\) jobs,
\(U_t\ge U_s\ge(M_J)_+\) and \(U_t\ge(M_K)_+\).

Given \(J\), the mean capacity per available job is \(1-\log S_s\).
Thus the expected sale rate at \(s\) minus the integrand above equals
\(\E[U_s-\chi_s M_J+\tau J(1-\chi_s)]\). At \(t\) the last term
becomes \(-\tau(S_s/S_t)K(1-\chi_t)\). Using \(\E[J\mid K]=S_s K/S_t\)
gives the sum
\[
 \E[U_s+U_t-\chi_sM_J-\chi_tM_K-\tau J(\chi_s-\chi_t)].
\]
Inside the expectation we have a nonnegative quantity when \(\chi_t=1\)
and at least \(2(M_J)_+-\chi_s(M_J+\tau J)\) otherwise.

\paragraph{A binomial calculation.}
Given \(J=j,K=k\), \(M_J\) has law \(\Gamma_j-j\log S_s-R_j\), where
\(\Gamma_j\) is a sum of \(j\) independent mean-one exponentials.
Indeed the extra \(k-j\) capacities are below \(-\log S_s\).
Let \(r\) be the least count with \(\chi_s=1\), skipping the calculation
if none exists. We lower bound the conditional mean of
\(2(M_J)_+-\chi_s(M_J+\tau J)\) by \(L_j\).

Both cases use the same finite sum. For \(j\ge1\) set
\[
 e_j(u)=\E(\Gamma_j-u)_+=e^{-u}\sum_{i=0}^{j-1}(j-i)\frac{u^i}{i!},
 \qquad d_j(u)=\E|\Gamma_j-u|=2e_j(u)+u-j \quad (u\ge0).
\]
The formula follows by integrating the gamma tail. For \(1\le j\le1900\),
numerical verification gives \(d_j'(j-1)<0<d_j'(j)\) and shows that
\(a_j/j\) decreases, where \(a_j=d_j(j)-d_j'(j)\).
Thus the minimum of \(d_j\) lies in \([j-1,j]\), and the tangent at \(j\)
bounds it below by \(a_j\).

For \(j\ge r\) the quantity to bound is \(|M_J|-\tau j\).
For \(j<r\) it is \(2(M_J)_+\). In this case
\(R_j\le R_r\le r(1-\log S_s+\tau)\), with
\(1-\log S_s\le1-\log(.29868)<2.21\) since \(S_s\ge1-c\).
We can therefore take \(L_0=0\) and
\[
 L_j=\begin{cases}
 a_j-\tau j & j\ge r,\\
 2e_j\big(j+2.21(r-j)+\tau r\big) & 1\le j<r .
 \end{cases}
\]

With these bounds \(L_j\) changes sign at most once, from positive
to negative. Since \(K\) given \(J=j\) has law
\(j+\mathrm{Bin}(m-j,(S_t-S_s)/(1-S_s))\), the weight
\(\Prob(\chi_t=0\mid J=j)\) decreases in \(j\). Hence
\(\E L_J\ge0\) suffices. We may also increase the two binomial
parameters of \(J\), since the ratio of the original to the enlarged
point probabilities decreases in \(j\).

For each \(k=298,\ldots,581\), cover \(k/1000\le S_s\le(k+1)/1000\)
using \(\tau=d\sqrt{1000/k}\) rounded up to a multiple of \(10^{-6}\)
and \(J\sim\mathrm{Bin}(1900,(k+1)/1000)\). Increasing \(\tau\) can only decrease each \(L_j\). It suffices to keep five terms below \(r\)
since all earlier terms are nonnegative. For \(1\le r\le1900\),
numerical verification gives
\[
 \sum_{j=\max(1,r-5)}^{1900}
 \binom{1900}{j}(k+1)^j(999-k)^{1900-j}\lfloor10^6 L_j\rfloor\ge0 .
\]
To enclose the finite sums one may bound \(e^u\) by its positive series
through order \(j+500\) with a geometric bound on the tail.
This proves the claimed bound. \hfill\(\square\)

\subsection{Implementing the deterministic policy}\label{sec:finitehit}

For the rest of this appendix \(m\ge1900\). Use the scalar problem of Section~\ref{sec:limit}.

\begin{lemma}[Realizing the sale rates]\label{lem:implement}
Without special buyers, the true online optimum is at least \(V\). In fact, one can realize the total sale rate of each type in any feasible trajectory and earn at least its reward.
\end{lemma}
\begin{proof} At any time and on each type let \(q\) be its prescribed sale probability, averaged over the available offers. Its probability of using one of the first \(j\) positions is at most \(\min(q,\widehat G_j(X))\).

Use elapsed time \(s=1-t\) and let \(N_s\) count actual sales. With \(r\) previous sales a fresh prefix of length \(j\) hits with probability \(A_j(r)=1-(r)_j/(m)_j\). Put \(\bar A_j=\E A_j(N_s)\). For a list of length \(k\), randomize between two consecutive prefix lengths, allowing zero, so that taking the first available job sells with probability \(\min(q,\bar A_k)\). Use the law of \(N_s\) to choose this mixture, independently of the realized state. The probability of selling in the first \(j\) positions is then \(\min(q,\bar A_j)\) for every \(j\le k\).

These prescriptions define a forward equation for the distribution \(\pi\) of \(N_s\). In fact the contribution from position \(j\) is the vector \(v_r=\pi_r(A_j(r)-A_{j-1}(r))\) scaled down to mass \(\min(\|v\|_1,(q-\bar A_{j-1})_+)\). Scaling a nonnegative vector down to a mass cap, with zero sent to zero, is \(2\)-Lipschitz in the vector in the \(1\)-norm and \(1\)-Lipschitz in the cap, by the triangle inequality. Thus the finite forward equation has a solution, with bounded measurable rates and the usual inflows and outflows preserving the probability simplex.

We next show that truncation at \(\bar A_k\) never reduces the target \(q\). The total birth rate \(\kappa_s(r)\) is nonincreasing in \(r\), since the same prefix mixture is used in each state. Writing \(M(s)=\E N_s\), we have
\[
 \frac{d}{ds}\E(N_s)_j
   =j\E[(N_s)_{j-1}\kappa_s(N_s)]
   \le j\E[(N_s)_{j-1}]M'(s).
\]
The covariance is nonpositive by opposite monotonicity. Induction and integration give \(\E(N_s)_j\le M(s)^j\). Since we never exceed the prescribed sale rates in expectation, \(M(s)\le m(1-X)\). Therefore \(\bar A_j\ge \widehat G_j(X)\) up to \(L_m\), and also thereafter by monotonicity. All prescribed rates are attained. Summing the prefix inequalities against successive payment differences proves the reward claim.

\end{proof}

\subsection{The finite buyer-weighted problem}\label{sec:finitebuy}

Take an optimal allocation for \(B^+\). Each ordinary type has an expected fraction \(Q=Q_k(v)=1-v^k\) served. Discard zero requests, count special assignments as reserve and complete the total mass to one. The resulting law \(\nu^0\) satisfies~\eqref{eq:cuts} since distinct job names still give independent ranks. Moving \(v>\gamma\) to the reserve as in Appendix~\ref{app:global} leaves all requests with \(v\le b\) unchanged.

With \(\omega=1/m\), Lemma~\ref{lem:twocuts} gives the hypothesis \(L>.01965/\sqrt m\) of Proposition~\ref{prop:global}. Section~\ref{sec:finiteerror} verifies the hit estimates used in its proof. We therefore have
\[
             \int y < 1-\gamma-.0002/\sqrt m .
\]

Keep the same requests, including the decision to move a request when \(v>\gamma\). In~\eqref{eq:freturn} increase the trial fraction in the targets and reserve to \(c\in[\gamma,.7014]\). Per unit of requested mass an ordinary type contributes \([c-\widetilde A_k/Q]_+\) if retained, and the maximum of this and \((c-t)_+\) if moved. The original reserve contributes \((c-t)_+\).

For \(Q\le .298\) the contribution is just \((c-t)_+\), since the request was moved and \(\widehat G_k(1-y)\ge1-y\ge .298\). Otherwise use
\[
 \max_{1\le h\le L_m} h c_h(.702)^{h-1}<1.5 .
\]
Indeed check \(h\le3\) directly. Thereafter the ratio of successive terms is at most \((4/3)\cdot .702/.957<1\). Since \(1.5/.298<5.1\), the two paths satisfy
\[
 |y_c(t)-y_\gamma(t)|\le c-\gamma+
            5.1\int_0^t |y_c(s)-y_\gamma(s)|\,ds .
\]
The total requested mass is one, so this estimate is uniform over the instance. Gronwall's inequality gives an area change at most \(e^{5.1}(c-\gamma)\). Since \(1+e^{5.1}<200\), the margin \(.0002/\sqrt m\) suffices for \(c=c_m^+\). The path in~\eqref{eq:freturn} dominates the one using the original requests. Thin special buyers to their assigned rates and omit the fictitious reserve. Lemma~\ref{lem:deadline} now gives \(V\ge c_m^+ B^+\), completing the proof of Lemma~\ref{lem:scalarbuy}. \hfill\(\square\)

\subsection{Two cuts in the offline problem}\label{sec:cutpair}

Let $\nu$ come from a finite offline allocation, after moving all cutoffs
$v>\gamma$ to the reserve. \begin{lemma}[Gain from a second cut]\label{lem:twocuts}
For the retained law we have
\begin{equation}\label{eq:finitecutloss}
                 L_\nu>\frac{.01965}{\sqrt m}\qquad(m\ge1900).
\end{equation}
\end{lemma}
The idea is to test the same buyers against two sets of jobs. The
allocation must obey the cheaper of the two bounds in every realization
of the capacities. Taking the minimum before averaging gives a gain
of order $1/\sqrt m$.

\paragraph{Choosing the buyers.}
Set $\delta_\eta=.176$, $\delta_b=.108$, $q=\delta_b/(\delta_\eta+\delta_b)$ and
$\theta_k=(1-q)\eta^k+qb^k$. The price $\varphi$ drops by at least $\delta_\eta$ at
$\eta$ and by at least $\delta_b$ at $b$. We also need
\[
 D_k(v)\ge\min\{\delta_\eta(v^k-\eta^k),\delta_b(b^k-v^k)\}
                    \qquad(\eta\le v\le b).
\]
Indeed, the derivative with respect to $v^k$ is
$\gamma P(T_k(v))-\varphi_*$, which decreases. By concavity and nonnegativity
at the endpoints it suffices to check the inequality at $v^k=\theta_k$.

The integration in Appendix~\ref{app:reference} gives
\[
\begin{gathered}
 .46435<\eta<.46437,\quad .68118<b<.68120,\quad .70131<\gamma<.70132,\\
 .50617<\varphi_*<.50620,\quad .39725<P_0<P_0+\xi<.39726,\quad P(.68)>.976.
\end{gathered}
\]
These bounds imply both price drops since $\varphi(\eta-)\ge\gamma P(\gamma)$.
For $k\ge7$, $T_k(\theta_k^{1/k})\ge\gamma(1-\theta_k)>.68$, so the derivative
is greater than $\delta_\eta$ up to the test point. For smaller $k$ the same
integration gives the following upper bounds in the last two columns.
\[
\begin{array}{c|c|c|c}
 k&t&\int_0^t x^k &\int_0^t P(1-x^k)\\\hline
 1&.59412&.27626&.18005\\
 2&.62622&.14234&.27384\\
 3&.65120&.07766&.32447\\
 4&.66824&.04451&.35277\\
 5&.67928&.02643&.36916\\
 6&.68644&.01609&.37903
\end{array}
\]
In each row $t-\int_0^t x^k>\gamma(1-\theta_k)$, so the last column bounds
$J_k(\theta_k^{1/k})$ from above. Its entry is less than
$P_0(1-b^k)+[\varphi_*(1-q)-\delta_\eta q](b^k-\eta^k)$, as required.

\paragraph{Taking the cheaper cut.}
Use the classes $A=\{(k,v):v^k\le \theta_k\}$. Since $b<\gamma$, all come
from the actual allocation. For a set $S$ of $j$ jobs with exponential
capacities $Z_i$, write
\[
 h(S)=\frac1m\sum_{i\in S}Z_i-
 \sum_k\int_A\left(\frac{\binom jk}{\binom{m}{k}}-v^k\right)\dd\nu_k(v).
\]
The mass assigned to $A$ per job is at most the capacity in $S$ per job
plus the rate in $A$ that can reach outside $S$. Subtracting the
expected assigned mass gives the upper bound $h(S)$ simultaneously
for all $S$. Thus $\E\min\{h(S_\eta),h(S_b)\}\ge0$ for any random sets.

For $z=\eta,b$ let $S_z$ consist of the $N_z$ smallest capacities, where
$N_z\sim\operatorname{Bin}(m,z)$ is independent of the capacities.
The expected binomial ratio is $z^k$. Put
$e_z=\E[\sum_{i\in S_z} Z_i]/m-\overline F(z)$. Then
\begin{align*}
 \E h(S_\eta)&=H_\nu(\eta)+e_\eta+
       \sum_k\int_{\eta^k<v^k\le \theta_k}(v^k-\eta^k)\dd\nu_k(v),\\
 \E h(S_b)&=H_\nu(b)+e_b+
       \sum_k\int_{\theta_k<v^k\le b^k}(b^k-v^k)\dd\nu_k(v).
\end{align*}
Weighting by $\delta_\eta,\delta_b$, the two extra integrals are covered by the bound
on $D_k$. Write $\psi(r)=\delta_\eta(-r)_++\delta_b(r)_+$ and
$\Delta_S=m(h(S_b)-h(S_\eta))$. Subtracting $(\delta_\eta+\delta_b)$ times the expected
minimum and using~\eqref{eq:gloss} gives
\begin{equation}\label{eq:twocutsloss}
 mL_\nu\ge m\E[\delta_\eta h(S_\eta)+\delta_b h(S_b)]-m(\delta_\eta e_\eta+\delta_b e_b)
           \ge \E\psi(\Delta_S)-m(\delta_\eta e_\eta+\delta_b e_b).
\end{equation}

\paragraph{The cost of random ranks.}
Write $Z_{(i)}$ for the ordered capacities, $Z_{(0)}=0$. By memorylessness
$W_i=(m-i)(Z_{(i+1)}-Z_{(i)})$, $0\le i<m$, are independent unit
exponentials. In particular
\[
 C_j=\sum_{r=1}^j Z_{(r)}=\sum_{i=0}^{m-1}\frac{(j-i)_+}{m-i}W_i .
\]
We have $e_z\le z/m$. Indeed, differentiating the binomial polynomial
$\E C_{N_z}/m$ gives $\E Z_{(B+1)}$ for an independent
$B\sim\operatorname{Bin}(m-1,z)$. With harmonic numbers $H_i$, this equals
\[
 H_m-\E H_{m-1-B}=\frac1m+\sum_{j=1}^{m-1}\frac{z^j}j
                 \le\frac1m+\overline F'(z).
\]
The equality follows by integrating $(1-\E t^{m-1-B})/(1-t)$ from zero
to one. Both costs vanish at zero.

\paragraph{The gain from taking the minimum.}
Let $p=\lceil.63m\rceil$, $Y=\sum_{i=0}^{p-1}W_i$ and
\[
 \mathcal W =\sum_{i=0}^{p-1}
       \frac{\E(N_b-i)_+-\E(N_\eta-i)_+}{m-i}.
\]
Each of the first $p$ spacings $W_i$ has conditional mean $Y/p$, and
the others are independent of $Y$. Thus $\E[\Delta_S\mid Y]=\mathcal W Y/p-d$ for a
constant $d$. Conditional Jensen gives
\[
 \E\psi(\Delta_S)\ge \frac{\mathcal W}{p}\inf_{c\in\R}\E\psi(Y-c).
\]

To bound $\mathcal W$ put $f(s)=((b-s)_+-(\eta-s)_+)/(1-s)$. By convexity
$\E(N_b-i)_+\ge(mb-i)_+$. The errors
$\E(N_\eta-i)_+-(m\eta-i)_+$ sum to at most $m\eta(1-\eta)/2$ over
all $i$, since $\sum_{i=0}^{m-1}(t-i)_+$ linearly interpolates
$t(t+1)/2$ between integers. As $m-p+1>.37m$, their contribution
to $\mathcal W$ is at most $.337$. The left sum for $f$ loses at most its
total increase $f(\eta)-f(0)<.189$. Hence
\[
 \mathcal W\ge m\int_0^{.63} f(s)\dd s-.527,\qquad
 \int_0^{.63} f=-(b-\eta)\log(1-\eta)+.63-\eta+
 (1-b)\log\frac{.37}{1-\eta}>.183 .
\]
It follows that $\mathcal W/\sqrt{pm}>.22978$.

Finally $Y$ has the gamma distribution of shape $p$ and rate one.
The minimum occurs at its $q$-quantile $c$, since the derivative is
$(\delta_\eta+\delta_b)\Prob(Y\le c)-\delta_b$. Integration by parts gives
\[
 \E\psi(Y-c)=(\delta_\eta+\delta_b)\frac{e^{-c}c^p}{\Gamma(p)}
             > (\delta_\eta+\delta_b)\,.373\sqrt p .
\]
For the inequality, $p-.36\sqrt p\le c\le p$. Indeed
$\Prob(Y\le p)=\Prob(\operatorname{Pois}(p)\ge p)\ge1/2$ by pairing
the masses at $p+j$ and $p-1-j$. On $0\le s\le4$, Stirling's lower
bound and $\log(1-r)\le-r-r^2/2$ bound the density of $(p-Y)/\sqrt p$
by $e^{-s^2/2}(1+s/(\sqrt p-4))/\sqrt{2\pi}$. The tail beyond four
is at most $e^{-8}$ by the exponential moment bound. Thus
\[
 \Prob(Y\le p-.36\sqrt p)\le
 \tfrac12-\frac{.36-.36^3/6}{\sqrt{2\pi}}
 +\frac1{\sqrt{2\pi}(\sqrt p-4)}+e^{-8}<q .
\]
Stirling's upper bound and $\log(1-r)\ge-r-r^2/(2(1-r))$ now give
\[
 \frac{e^{-c}c^p}{\Gamma(p)\sqrt p}\ge
 \frac1{\sqrt{2\pi}}
 \exp\left(-\frac{.36^2}{2(1-.36/\sqrt p)}-\frac1{12p}\right)>.373 .
\]
Substituting in~\eqref{eq:twocutsloss} yields
$L_\nu\sqrt m>.284\cdot.373\cdot.22978-(\delta_\eta\eta+\delta_b b)/\sqrt m>.01965$.

\subsection{The cost of smaller hit probabilities}\label{sec:finiteerror}

We prove~\eqref{eq:ferr} for any path~\eqref{eq:freturn} with \(\omega=1/m\). Use \(\bar y,z,\bar z\) from Appendix~\ref{app:global}, put \(g_0=\bar\gamma\) and abbreviate \(A_k^y\) by \(A_k\). The proof uses only the cuts and the equation for \(y\).

\paragraph{One request.}
For now suppose \(y\le \bar y\). Write \(Q=Q_k(v)\) and \(Q_0=1-\gamma^k\). For \(Q\ge Q_0\) the increase per unit rate is at most \(A_k-\widetilde A_k\), and vanishes once \(\widetilde A_k\ge\gamma Q\). For \(Q<Q_0\) the increase divided by \(Q\) is
\(
 ([\gamma-\widetilde A_k/Q]_+-(\gamma-t)_+)_+
\).
This is increasing in \(Q\). At \(Q_0\) it is at most the ordinary increase divided by \(Q_0\), since \(A_k\ge Q_0 t\). Hence it suffices to bound the increase per unit requested mass for \(Q\ge Q_0\).

For \(2\le k\le26\) put \(C_k=1000^k/(1000)_k,\ e_k=1000(C_k-1)\) and \(I=\int_0^1 \bar y^k\). Then \(c_k\le C_k\), \(m(c_k-1)\le e_k\) by the power series in \(1/m\). Multiplying the increase by \(m\), we have the pointwise bound \(e_k\min(I,g_0^kt)\) per unit rate. The increase vanishes by \(T=g_0 Q+C_k I\) if \(T\le1\). Its integral against \(\beta\), still multiplied by \(m\), is at most
\[
 e_k\int_0^1 \bar y(s)^k[1.31(1-s)-1+T]_+\,ds.
\]
Indeed interchange the integrals and use \(P(\min(1,T))-P(s)\le1.31(1-s)-1+T\) for \(s\le\min(1,T)\), by concavity and \(P'\ge1\). The display is convex in \(Q\). Evaluating at \(1-g_0^k,1\) bounds it by \(.263Q\). The same calculation gives \(e_k I<\min(.29,.38(1-g_0^k))\) and \(e_k g_0^k<2.1(1-g_0^k)\). Use left sums on 1024 equal cells for both integrals, whose integrands decrease. Degree one has no loss.

For \(27\le k\le L_m\), \(\log c_k\le k(k-1)/(2(m-L_m))<.95\), since the upper bound with \(6\log m+1\) substituted for both \(k,L_m\) decreases from \(m=1000\). Thus \(m(c_k-1)\le1.4k(k-1)\). Per unit requested mass the scaled increase is at most
\(1.4k(k-1)g_0^kt/(1-g_0^k)\), whose coefficient decreases from less than \(.263/1.31\). For \(k>L_m\), use \(m\le\exp(L_m/6)\) and \(c_{L_m}<2.6\) to bound the coefficient by \(2.6(.84)^{L_m}/(1-g_0^{L_m})\), smaller still. This proves the two error estimates since total requested mass is at most one. We also obtained \(m(A_k-\widetilde A_k)\le .29\) for every \(k,t\).

\paragraph{Checking the assumed bound.}
Recall the solution \(z'=\overline F(z)-1,\ z(0)=\gamma\) of Appendix~\ref{app:global}. For \(t\le\gamma\) the cuts give
\[
 y(t)\le\gamma-t+\int_0^t \overline F(y(s))\,ds+\mathcal E(y)(t).
\]
The bound \(m\mathcal E(y)(t)\le2.1t\) used only \(y\le\gamma\), so \(y\le\gamma-.657t\). Up to any first contact with the other line the pointwise error is at most \(.38/m\), since it uses only the preceding trajectory. Consequently
\[
 y(t)\le \bar z(t)=z(t)+.38e^{1.22t}/m
 \le\gamma+.09082-t+.90/m
\]
by Gronwall's inequality, since \(\overline F'\le1.22\) on \([0,\gamma]\) and \(z(\gamma)<.09082\). This precludes contact, and \(y\) decreases after \(\gamma\). The reference path satisfies the same bounds with zero error, since \(x\le z\) through \(\gamma\). Thus~\eqref{eq:ferr} holds.

\section{Bounds for the two populations}\label{app:sepcheck}

We verify the three estimates used in Section~\ref{sec:two}.
All numerical comparisons here use the enclosures of
Appendix~\ref{app:reference}.

\paragraph{The cut in population 1.}
Between \(b\) and \(z_D\) the only stationary point of \(H\) is a
maximum. Indeed on \([\eta,1)\) the three double zeros \(\eta,b,z_D\)
already force five zeros of \(H'\) and hence four of \(H''\), the maximum possible.
Thus on \([\theta,.99]\) the minimum is at an endpoint. For \(b\le z\le\theta\), differentiation gives
\[
 H''(z)\ge \frac1{.319}-2\lambda^*_2-6\lambda^*_3\theta-12\lambda^*_4\theta^2
                      -73\cdot72\lambda^*_{73}\theta^{71}>.07.
\]
Hence \(H(\theta)>.035(\theta-b)^2>10^{-7}\) since \(\theta-b>.0018\).
At the other endpoint subtract the cut at one to obtain
\(H(.99)\ge \lambda^*_{73}(1-.99^{73})-F(.01)>.008\).

\paragraph{Cost of changing the buyers.}
At price \(P\) and free fraction \(X\), integrated surplus minus
\(\gamma\) times offline payment is \(-J_k(v)\) per unit rate of
an ordinary buyer and \(-P_0\) for a flexible buyer, by the
deadline equation and~\eqref{eq:J}. Both new types have the latter
value. Equality in~\eqref{eq:pricegap} on the degree-73 interval gives
\[
\begin{aligned}
 J_{73}(v)-\ell P_0
 &=\int_v^\eta 73z^{72}\varphi(z)\,dz
    +(\varphi_*-P_0)(b^{73}-\eta^{73})+\xi(z_D^{73}-b^{73})\\
 &\le \eta^{73}+.12 b^{73}.
\end{aligned}
\]
Here \(\varphi\le\gamma P(1)<1\), \(\varphi_*-P_0<.11\) and
\(\xi/b^{73}<.006\). Multiplying by the total removed rate
\((1+\theta)r\) gives less than \(.001rM\).

\paragraph{Recovery by changing the free fractions.}
Let \(a_i(t)\) be the slope with respect to \(u_i\) at \(u_1=u_2=X\), per job of
population \(i\), and \(B_k(t)=\int[P(T_k(v))-P(t)]_+\,d\mu_k(v)\).
The integrand is a sum of functions of the individual free fractions.
Changing \(u_i\) by \(h\) increases its term per local job by at most
\[
 a_i h-\kappa h^2,\qquad
 \kappa(t)=\begin{cases}1/2&t\le L,\\ B_2(t)&t>L.\end{cases}
\]
Indeed, for \(h\le x\) and \(k=2,3,4\),
\((x-h)^k-x^k+kx^{k-1}h\ge(k-1)x^{k-2}h^2\).
Through time \(L\) these buyers have surplus at least \(.63\)
above either price since \(T_k\ge\gamma Q_k(v)\) and \(P'\ge1\).
As \(x>.67\) their combined coefficient is at least
\(.63(\lambda^*_2+2x \lambda^*_3+3x^2\lambda^*_4)>.5\).
After \(L\) degree two suffices. Since \(B_2\le 1.31\lambda^*_2<.17\),
\(\kappa\ge B_2\) everywhere.

The original slopes vanish. Per unit rate removed the change in
slope is at most \(73x^{72}B_{73}/\lambda^*_{73}\le10^{-8}B_2\), since all
degree-73 deadlines precede all degree-two deadlines and
\(73\gamma^{72}/\lambda^*_2<10^{-8}\).
The price change contributes at most \(|d'|+2d\) in population 2
since \(\sum k \lambda^*_k x^{k-1}<2\). Thus
\[
 |a_1|\le\frac r{\rho_1}(d+10^{-8}B_2),\qquad
 |a_2|\le |d'|+2d+\frac{\theta}{6}10^{-8}B_2 .
\]
Complete the square and apply the triangle inequality in \(L^2\) to
bound the total recovery \(\mathcal R\), taking \(0/0=0\).
\[
 \begin{aligned}
 \sqrt{\mathcal R/r}&\le
 \left(\int_0^1\frac{\rho_1 a_1^2+\rho_2 a_2^2}{4r\kappa}\,dt\right)^{1/2}\\
 &\le \sqrt{\frac{r}{2\rho_1}}\|d\|_2+
       \sqrt{3}(\|d'\|_2+2\|d\|_2)+10^{-8}
 <2\|d'\|_2 .
 \end{aligned}
\]
Indeed the removal terms cost at most
\(10^{-8}\sqrt{(r/\rho_1+\theta^2/6)\int B_2/4}\le10^{-8}\).
The final inequality uses \(r<\rho_1\), \(\|d\|_2\le L\|d'\|_2\)
and \(\|d'\|_2>8\cdot10^{-7}\).
\end{document}